\documentclass[
 reprint,
 superscriptaddress, 
 amsmath,
 amssymb,
 aps,
 prab,
 longbibliography
]{revtex4-2}

\usepackage{graphicx}%
\usepackage{dcolumn}%
\usepackage{bm}%
\usepackage{mathrsfs} %
\usepackage{amsmath}  %
\usepackage{enumitem}
\usepackage{graphicx}
\usepackage{hyperref}
\hypersetup{hidelinks}
\usepackage[capitalize]{cleveref}  %
\usepackage{textcomp}
\usepackage{xcolor}

\newcommand{\GP}{GUINEA-PIG++}
\newcommand{\WX}{WarpX}

\begin{document}

\title{Numerical Convergence of Beam-Beam Simulations in the High-Disruption Regime}

\author{Laith Gordon}
\email{laith@princeton.edu}
\affiliation{SLAC National Accelerator Laboratory, Menlo Park, CA 94025, USA}
\affiliation{Stanford University, Stanford, CA 94305, USA}
\affiliation{Department of Physics, Princeton University, Princeton, NJ 08544, USA}

\author{Arianna Formenti}
\affiliation{Accelerator Technology and Applied Physics Division,
Lawrence Berkeley National Laboratory, Berkeley, CA 94720, USA}

\author{Spencer Gessner}
\affiliation{SLAC National Accelerator Laboratory, Menlo Park, CA 94025, USA}
\affiliation{Stanford University, Stanford, CA 94305, USA}

\author{Lindsey Gray}
\affiliation{Fermi National Accelerator Laboratory, Batavia, IL 60510, USA}

\author{Peter Kicsiny}
\affiliation{SLAC National Accelerator Laboratory, Menlo Park, CA 94025, USA}

\author{Emilio Nanni}
\affiliation{SLAC National Accelerator Laboratory, Menlo Park, CA 94025, USA}
\affiliation{Stanford University, Stanford, CA 94305, USA}

\author{Dimitris Ntounis}
\affiliation{SLAC National Accelerator Laboratory, Menlo Park, CA 94025, USA}
\affiliation{Stanford University, Stanford, CA 94305, USA}

\author{Caterina Vernieri}
\email{caterina@slac.stanford.edu}
\affiliation{SLAC National Accelerator Laboratory, Menlo Park, CA 94025, USA}
\affiliation{Stanford University, Stanford, CA 94305, USA}

\date{\today}

\begin{abstract}
Reliable beam-beam simulations are essential for predicting luminosity and beam-induced backgrounds at future colliders. Lowering the vertical emittance increases the disruption, which leads to complicated beam dynamics at small transverse scales. We study centered, head-on Cool Copper Collider collisions at $250$\,GeV using the particle-in-cell simulators GUINEA-PIG++ and WarpX. Over normalized vertical emittances of $2$--$20$\,nm, a semi-analytic pinch model predicts that the required vertical grid resolution scales as $D_y^{0.47}$, while convergence scans show a much steeper macroparticle requirement, approximately $D_y^{3.5\text{--}3.7}$. With the recommended numerical configurations, the luminosity predictions of the two simulators agree with each other within $2\%$ over vertical emittances of $8$--$20$\,nm and within $1.5\%$ over $40$--$100$\,nm.
At lower emittance, the comparison remains limited by extrapolation of the GUINEA-PIG++ requirements and by the unresolved longitudinal and time-step convergence of WarpX.
GUINEA-PIG++ further predicts that reducing the emittance from $20$ to $2$\,nm increases the incoherent-pair yield less rapidly than the luminosity, while the number reaching the detector grows approximately in proportion to it.

\end{abstract}

\maketitle
\section{\label{sec:intro}Introduction}

Beam-beam simulations are essential in high-luminosity collider design~\cite{YokoyaChen_1992}, where interaction-point (IP) beam parameters must be translated into predictions for luminosity performance and beam-induced backgrounds (BIB) to evaluate physics potential. This is especially important in the high-disruption regime, where beam pinching focuses the incoming beams to a small fraction of their initial size and can produce several compressions during a single crossing~\cite{ChenYokoya1988,Chen_IPAC_1993}. These collision-generated scales, and the repeated compressions through them, place stronger demands on the transverse and longitudinal resolution and on the macroparticle statistics than the incoming beam dimensions alone would suggest. If these requirements are not met, the predicted luminosity can vary significantly due to the numerical configuration.

An opportunity to examine these numerical challenges arises in studies of low-emittance beam parameters for the Cool Copper Collider (C\textsuperscript{3}), a proposed $e^+e^-$ linear collider designed to operate at $250$\,GeV, with an upgrade path to $550$\,GeV~\cite{Vernieri_2023}. Previous C\textsuperscript{3} studies used the particle-in-cell (PIC) beam-beam simulator \GP{}~\cite{guineacode} to optimize beam parameters and evaluate their impact on luminosity and BIB~\cite{2024PhRvS..27f1001N,2026JInst..2102024N}. Extending these simulations to lower vertical emittance strengthens the disruption, and there the numerical configuration used in those studies no longer gives stable luminosity predictions.

To quantify these demands, we use a physics-motivated model that follows the vertical beam envelope through the crossing and gives, as functions of the vertical disruption parameter $D_y$, the size of the pinched core, the number of times the beam is compressed, and the errors associated with those compressions. Because the grid must resolve that core at every compression, the model predicts how the vertical-resolution requirement scales with $D_y$. It also predicts how far the macroparticles concentrate in the core, but not how strongly their shot noise disturbs the collision. We leave the disruption dependence of the macroparticle requirement to an empirical fit. Our model and all simulations assume centered, head-on collisions. An offset between the beams can grow during a strongly disrupted crossing through the beam-beam kink instability~\cite{YokoyaChen_1992}, though this case is not studied systematically in this paper. We test the resulting requirements with \GP{} and with the independent PIC simulator \WX{}~\cite{Nguyen2024,FormentiWarpXBeamBeam2026}. For \GP{} we start from the numerical configuration used in the previous C\textsuperscript{3} studies~\cite{2024PhRvS..27f1001N,2026JInst..2102024N}, and for \WX{} from a configuration with the same $512\times512$ transverse grid and $10^5$ macroparticles. We show that, in the low-emittance, high-disruption regime, these initial configurations cease to satisfy the convergence criterion, and the shortfall grows as the emittance decreases.

The methodology presented here could be adapted to circular colliders such as FCC-ee~\cite{Abada2019,fccFSR}. FCC-ee, however, has a large crossing angle and crab-waist optics, which couple the horizontal and longitudinal coordinates in the collision region and cause the vertical waist to follow the trajectory of the opposing bunch. Its multi-turn dynamics introduce additional scales that are absent from the single-pass, head-on C\textsuperscript{3} configuration. Although the disruption-dependent requirements derived here cannot be transferred directly to FCC-ee, the methodology provides a framework for its study: the collision-generated scales must be identified for the relevant geometry, and the grid, timestep, and macroparticle requirements must then be established through dedicated convergence scans. FCC-ee therefore requires its own physical model and empirically validated numerical requirements~\cite{Kicsiny2024,KicsinyIPAC2025}.

In this article, \Cref{sec:params} introduces the C\textsuperscript{3} parameters and the disruption regime. \Cref{sec:setup} describes the numerical configurations of the two PIC simulators. \Cref{sec:grid_resolution} derives the scaling forms of the numerical requirements. \Cref{sec:tuning and validation} determines the recommended numerical configurations, tests the scaling model, and compares the resulting luminosity predictions. \Cref{sec:bib} applies the recommended \GP{} configuration to BIB.

\section{\label{sec:params}Low-Emittance, High-Disruption Regime}
At fixed bunch parameters and optics, the geometric luminosity scales as $\mathscr{L}_{\mathrm{geom}}\propto(\sigma_x^*\sigma_y^*)^{-1}\propto(\epsilon_x^*\epsilon_y^*)^{-1/2}$, where $\epsilon_x^*, \epsilon_y^*$ are the normalized emittances at the IP. All emittance values quoted in this paper are normalized. With $\epsilon_x^*$ fixed, lowering the vertical emittance therefore offers a promising route to a sizable luminosity increase. It also strengthens the beam-beam focusing during the collision, pushing the beams into a high-disruption regime in which progressively smaller spatial scales must be represented.

Achieving such low emittances requires a dedicated damping ring (DR) to reduce the injected beam emittance, followed by compression to the bunch length required at the IP. Dedicated damping-ring studies indicate that nanometer-scale vertical emittances may be achievable, subject to alignment, energy-spread, and emittance-preservation constraints~\cite{andorf2026dampingringoptimizationnatural}. A C\textsuperscript{3}-specific damping-ring and bunch-compressor study indicates that $\mathcal{O}(100)$\,\textmu m bunch lengths may be achievable~\cite{andorf2026dampingringoptimizationnatural} and identifies $\epsilon_y^*=1$\,nm as the lowest value expected from the combined system~\cite{c3esppu2025}.

The simulations in this work take the published C\textsuperscript{3}-250 PS1 beam-parameter set in \cref{tab:c3_params} as the baseline~\cite{2024PhRvS..27f1001N,2026JInst..2102024N}. The low-emittance scan retains the PS1 bunch format and optics while varying $\epsilon_y^*$ from $20$ to $0.5$\,nm, with the beams colliding head-on and centered, with no imposed vertical offset, and every other beam parameter held fixed. Values down to $1$\,nm probe the range that the present C\textsuperscript{3} injector design is projected to deliver. The $0.5$\,nm point is included not as a candidate design value, but as an extension into a more strongly disrupted regime in which the numerical scaling can be tested.

\begin{table*}
\caption{\label{tab:c3_params}C$^3$-250 physical and operational parameters used in this study. The low-emittance scan retains the PS1 parameters and varies only $\epsilon_y^*$~\cite{2024PhRvS..27f1001N,2026JInst..2102024N}.}
\begin{ruledtabular}
\begin{tabular}{llcc}
\textrm{Parameter} & \textrm{Symbol} [\textrm{Unit}] & \textrm{PS1 baseline} & \textrm{Low-emittance scan}\\
\colrule
Center-of-mass energy & $\sqrt{s_0}$ [GeV] & 250 & 250\\
RMS bunch length & $\sigma_z$ [\textmu m] & 100 & 100\\
Horizontal beta function at IP & $\beta_x^*$ [mm] & 12 & 12\\
Vertical beta function at IP & $\beta_y^*$ [mm] & 0.12 & 0.12\\
Norm. horizontal emittance at IP & $\epsilon_x^*$ [nm] & 900 & 900\\
Norm. vertical emittance at IP & $\epsilon_y^*$ [nm] & 20 & $0.5$--$20$\\
RMS horizontal beam size at IP & $\sigma_x^*$ [nm] & 210 & 210\\
RMS vertical beam size at IP & $\sigma_y^*$ [nm] & 3.1 & $0.50$--$3.1$\\
Number of bunches per train & $n_b$ & 133 & 133\\
Train repetition rate & $f_r$ [Hz] & 120 & 120\\
Bunch population & $N_e$ [$10^9$ particles] & 6.24 & 6.24\\
Instantaneous luminosity & $\mathscr{L}_{\mathrm{inst}}$ [$10^{34}$ cm$^{-2}$s$^{-1}$] & 1.35 & --\\
\end{tabular}
\end{ruledtabular}
\end{table*}

For $e^+e^-$ opposite-sign beams, the electromagnetic field of each bunch focuses the other toward the beam axis, causing the beams to pinch during the crossing. The strength of this focusing is quantified by the vertical disruption parameter~\cite{ChenYokoya1988,Schulte1996}
\begin{equation}\label{eq:Dy}
D_y = \frac{2\,r_e\,N_e\,\sigma_z}{\gamma\,\sigma_y^*\,(\sigma_x^* + \sigma_y^*)}, 
\end{equation}
where $r_e$ is the classical electron radius, $N_e$ the electron bunch population, $\sigma_z$ the length of each bunch, and $\gamma$ their Lorentz factor. 
For flat beams ($\sigma_x^* \gg \sigma_y^*$), \cref{eq:Dy} simplifies to
\begin{equation}\label{eq:Dy_flat}
D_y \approx \frac{2\,r_e\,N_e\,\sigma_z}{\gamma\,\sigma_x^*\,\sigma_y^*} = \frac{2\,r_e\,N_e\,\sigma_z}{\sqrt{\epsilon_x^*\,\epsilon_y^*\,\beta_x^*\,\beta_y^*}},
\end{equation}
where $\beta_x^*, \beta_y^*$ are the beta functions of the bunches at the IP.

At fixed optics and $\epsilon_x^*$ the disruption grows as $D_y \propto (\epsilon_y^*)^{-1/2}$. The horizontal disruption parameter, obtained from \cref{eq:Dy} with $\sigma_x^*$ replacing $\sigma_y^*$ and using $\sigma_x^* + \sigma_y^* \approx \sigma_x^*$, is
\begin{equation}\label{eq:Dx}
D_x \approx \frac{2\,r_e\,N_e\,\sigma_z}{\gamma\,\sigma_x^{*2}},
\end{equation}
which depends only on the horizontal beam size and is therefore independent of $\epsilon_y^*$.
 
The low-emittance scan of \cref{tab:c3_params} is therefore also a disruption scan: as $\epsilon_y^*$ decreases from $20$ to $0.5$\,nm, $D_y$ increases from $21.5$ to $137.8$ at a constant $D_x \approx 0.3$. The beams are strongly disrupted vertically and weakly disrupted horizontally, and this disruption asymmetry governs the numerical behavior examined in the rest of this paper. When $D_y \gg 1$, the beam is focused to a minimum vertical size $\sigma_y^{\text{min}} \ll \sigma_y^*$ during the crossing, and the majority of the luminosity is generated in this pinched region.

\begin{figure}[htbp]
\centering
\includegraphics[width=\columnwidth]{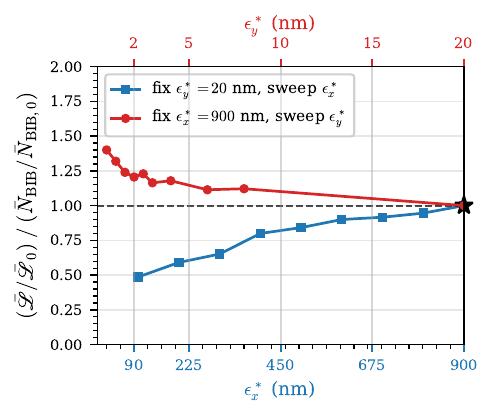}
\caption{\label{fig:lumi_bib_tradeoff} Luminosity gain vs.\ beam-induced background cost relative to the
PS1 baseline $(\epsilon_x^* = 900\,\mathrm{nm},\,\epsilon_y^* = 20\,\mathrm{nm})$.
The ordinate is the ratio
$(\bar{\mathscr{L}}/\bar{\mathscr{L}}_0)/(\bar{N}_{\mathrm{BIB}}/\bar{N}_{\mathrm{BIB},0})$, where $N_{\mathrm{BIB}}$ is the simulated number of beam-induced-background particles reaching the detector per bunch crossing:
values $>1$ indicate that the luminosity gain outpaces the increase in BIB,
while $<1$ indicates the opposite.
The $\epsilon_y^*$ scan covers $0.5$--$20$\,nm and the $\epsilon_x^*$ scan $100$--$900$\,nm.
The two linear axes are aligned so that both curves share the baseline
(\textasteriskcentered) at the right edge.
All simulations use the \GP{} numerical configuration used in the previous C\textsuperscript{3} studies
(grid $512\times512\times25$, $n_t=6$, $n_m=10^5$, fast Fourier transform (FFT) field solve),
with $\bar{\mathscr{L}}$ and $\bar{N}_{\mathrm{BIB}}$ averaged over 15 independent seeds per point. }%
\end{figure}

For the exploratory scans shown in \cref{fig:lumi_bib_tradeoff}, we retained all other PS1 beam parameters and varied $\epsilon_y^*=0.5$--$20$\,nm at $\epsilon_x^*=900$\,nm and $\epsilon_x^*=100$--$900$\,nm at $\epsilon_y^*=20$\,nm, each relative to the PS1 baseline. Each point was simulated with \GP{} using the initial numerical configuration from the previous C\textsuperscript{3} studies~\cite{2024PhRvS..27f1001N,2026JInst..2102024N} and 15 independent random seeds.

\Cref{fig:lumi_bib_tradeoff} motivates fixing $\epsilon_x^*=900$\,nm and scanning $\epsilon_y^*$. In this exploratory \GP{} study, luminosity grows faster than BIB as $\epsilon_y^*$ is reduced, whereas the opposite trend appears when $\epsilon_x^*$ is reduced. Reducing $\epsilon_y^*$ from $20$ to $0.5$\,nm raises the luminosity by a factor of $4.6$ and the background reaching the detector by $3.3$. Reducing $\epsilon_x^*$ from $900$ to $100$\,nm raises the luminosity by $10.2$ and the background by $20.9$. Because this numerical configuration is under-resolved at the lowest emittances, the comparison is used only to select the scan direction.%

\section{\label{sec:setup}Numerical Modeling and Convergence Problem}

Both simulators considered in this work, \GP{} and \WX{}, represent each bunch with macroparticles, deposit their charge onto a numerical grid, and solve a Poisson problem for the electrostatic potential generated by each bunch. From this potential, they construct the corresponding laboratory-frame electric and magnetic fields and interpolate the resulting Lorentz force back to the macroparticles. We denote the transverse grid resolutions by $n_x$ and $n_y$, the longitudinal discretization by $n_z$, and the number of macroparticles per bunch by $n_m$; the simulator-specific meaning of $n_z$ is described below.

We define the dimensionless grid cut multipliers $c_x$, $c_y$, and $c_z$ such that

\begin{equation}\label{eq:cuts}
\text{cut}_x = c_x\,\sigma_x^*, \qquad \text{cut}_y = c_y\,\sigma_y^*, \qquad \text{cut}_z = c_z\,\sigma_z, 
\end{equation}
where $\text{cut}_i$ is the half-width of the simulation box along axis $i$, which spans $[-\text{cut}_i,\,\text{cut}_i]$ about the bunch center.

The corresponding cell widths are
\begin{equation}\label{eq:cell_widths}
\Delta x = \frac{2\,c_x\,\sigma_x^*}{n_x}, \qquad \Delta y = \frac{2\,c_y\,\sigma_y^*}{n_y}, \qquad \Delta z = \frac{2\,c_z\,\sigma_z}{n_z}.
\end{equation}
 
\GP{}~\cite{Schulte1996,guineacode} solves a transverse Poisson problem on overlapping longitudinal beam slices. The parameter $n_z$ specifies the number of slices, and each slice-overlap interval is divided into $n_t$ substeps.

\WX{}~\cite{FormentiWarpXBeamBeam2026} instead performs the electrostatic calculation on a fixed three-dimensional grid, where $n_z$ counts the longitudinal grid cells. The timestep is set to $\Delta t=L_z/(2cn_z)$, where $L_z=2c_z\sigma_z$ is the longitudinal box length, so increasing $n_z$ refines both the longitudinal grid and the timestep. As in \GP{} with $n_t=1$, each step advances half a longitudinal cell, and $n_{z,\text{\GP{}}}=n_{z,\text{\WX{}}}/2$ gives the same number of steps per crossing to within one. Because the longitudinal boxes differ ($c_z=3.5$ in \GP{} and $8$ in \WX{}), the physical step is then $12.5\%$ shorter in \GP{}.

The initial numerical configurations used as starting points for the convergence study and the relevant simulator differences are summarized in \cref{tab:code_comparison}. Further implementation details are given in Appendix~\ref{app:codes}. All simulations in this work used \GP{} 1.2.2 and \WX{} 26.06.
 
\begin{table*}[t]
\caption{\label{tab:code_comparison}Numerical parameters and solver characteristics compared in this study. The cut multipliers set the domain half-extents through $\mathrm{cut}_i=c_i\sigma_i$, as defined in \cref{eq:cuts}. The symbol $\ell_i$ denotes the charge-deposition order along axis $i$.}
\begin{ruledtabular}
\begin{tabular}{lcc}
\textrm{Feature} & \textrm{\GP{}} & \textrm{\WX{}}\\
\colrule
Field solve & 2D slice-wise FFT Poisson & 3D full-domain integrated-Green-function (IGF) FFT Poisson \\
Boundary treatment & Open, tabulated Green's function & Open, analytic integrated Green's function \\
Deposition order $(\ell_x,\ell_y,\ell_z)$ & $(1,1,0)$ & $(3,3,3)$ \\
Field from potential & One-cell difference & Centered two-cell difference \\
Charge filter & None & Bilinear, one pass per axis \\
Longitudinal field components & $E_z = B_z = 0$ & $E_z \sim \mathcal{O}(1/\gamma^2)$, $B_z \simeq 0$ \\
Cut multipliers $(c_x, c_y, c_z)$ & $(20, 20, 3.5)$ & $(16, 16, 8)$ \\
Initial grid $(n_x, n_y, n_z)$& $(512, 512, 25)$ & $(512, 512, 256)$ \\
Steps per crossing & $(2n_z-1)\,n_t = 294$ & $n_z = 256$ \\
Macroparticles per bunch $n_m$ & $10^5$ & $10^5$ \\
\end{tabular}
\end{ruledtabular}
\end{table*}

Throughout this work, a numerical parameter $n_i$, $i\in\{x,y,z,m\}$, is considered converged when the seed-averaged luminosity $\bar{\mathscr{L}}$ satisfies
\begin{equation}\label{eq:convergence_criterion}
\frac{|\bar{\mathscr{L}}(n_i)-\mathscr{L}_\infty^{(i)}|}
{\mathscr{L}_\infty^{(i)}} \leq \tau,
\end{equation}
where $\mathscr{L}_\infty^{(i)}$ is the asymptotic luminosity for the specified sweep of $n_i$, and $\tau=5\%$ is the chosen tolerance. In the \GP{} grid-convergence scans, $n_m$ increases with the cell count to keep the macroparticle density constant. %
 
\begin{figure}[htbp]
\centering
\includegraphics[width=\columnwidth]{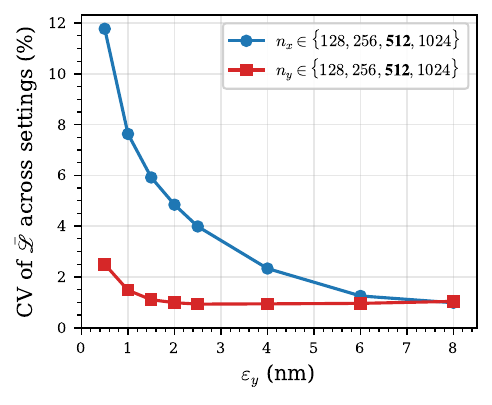}
\caption{\label{fig:InstabilityPlot}Coefficient of variation (CV) of luminosity as a function of $\epsilon_y^*$ at $\epsilon_x^*=900$\,nm for scans of $n_x$ and $n_y$ in \GP{} with the numerical configuration used in the previous C\textsuperscript{3} studies~\cite{2024PhRvS..27f1001N,2026JInst..2102024N}. At each emittance, luminosity is averaged over 15 independent seeds for each of four values of $n_x$ (blue) or $n_y$ (red); the CV is their standard deviation divided by their mean.}
\end{figure}

Using the initial \GP{} configuration of \cref{tab:code_comparison} as the starting point, we varied $n_x$ and $n_y$ to test the numerical stability of the low-emittance scan. At each $\epsilon_y^*$, the luminosity is first averaged over 15 independent seeds for each of four values of $n_x$ or $n_y$, with $n_m = 10^5$ held fixed. \Cref{fig:InstabilityPlot} shows the coefficient of variation (CV) across the four seed-averaged luminosities of each scan, defined as their standard deviation divided by their mean. It increases rapidly below $\epsilon_y^*\sim8$\,nm ($D_y\gtrsim34$), motivating the hypothesis that a fixed numerical configuration becomes inadequate in the high-disruption regime. Because $n_m$ is held fixed, these sweeps do not separate grid resolution from macroparticle sampling. This interpretation is tested in \cref{sec:gp_tuning} and \cref{fig:nx_ladders}, where scans at $n_x=256$--$1024$ converge to the same luminosity once $n_m$ is converged, while the required $n_m$ grows steeply with disruption.
 
Repeating the $n_x$ scan with a different transverse Poisson solver, selected through the \GP{} input option \texttt{integration\_method} (method~3, which relaxes the potential iteratively on the slice interior instead of convolving the charge with the Green's function by FFT), reproduces the same increase in CV toward low emittance (Appendix~\ref{app:gp_impl}). The dependence is therefore not specific to the Poisson solver.
 
The central question is therefore how $n_x$, $n_y$, $n_z$, and $n_m$ must scale with $D_y$ to keep the predicted luminosity stable under further numerical refinement. The initial numerical configurations do not satisfy this requirement across the full scan.

\section{\label{sec:grid_resolution}Physical Basis of the Numerical Requirements}
 
\Cref{sec:setup} showed that the \GP{} numerical configuration used in the previous C\textsuperscript{3} studies fails once $D_y$ is large and that changing its transverse Poisson solver does not remove the dependence on discretization. This section identifies the collision-generated scales that motivate requirements on $n_y$, $n_x$, $n_z$, and $n_m$. The derivation assumes that, in the flat-beam regime $D_y\gg1\gg D_x$, the vertical resolution is controlled by the smallest scale generated by the beam-beam pinch, whereas the horizontal and longitudinal resolutions are controlled by the incoming beam dimensions. The model predicts the vertical-resolution exponent, while the disruption dependence of the macroparticle requirement is determined empirically. \Cref{sec:tuning and validation} determines the numerical requirements from convergence scans and tests the model assumptions.
 
 The vertical beam size evolves during the collision due to beam-beam disruption, but the grid cuts and cell widths are set by the initial values $\sigma_{x,y}^*$ at the interaction point (\cref{tab:c3_params}).

\subsection{\label{sec:ny_derivation}Pinched-core scale and vertical resolution: $n_y$}

The number of vertical cells is the box height divided by the cell width, $n_y = 2c_y\sigma_y^*/\Delta y$ by \cref{eq:cell_widths}. Because the box is tied to the incoming beam, we separate the requirement into three factors: the box height $2c_y$ in units of $\sigma_y^*$, the compression factor $\sigma_y^*/\sigma_{\text{res}}$ from the incoming beam size to the smallest scale generated during the collision, and the number of cells $\nu$ required across that scale,
\begin{equation}\label{eq:ny_factors}
n_y^{\text{req}} = 2\,c_y\,\frac{\sigma_y^*}{\sigma_{\text{res}}}\,\nu .
\end{equation}
The first factor sets the simulation box, the second describes the beam compression, and the third sets the resolution required across the compressed beam.

If the grid had only to represent the incoming beam, $\sigma_{\text{res}}$ would be $\sigma_y^*$ and $\nu$ a fixed number $N_0$ of cells per beam standard deviation. For the transverse cloud-in-cell (CIC) deposition used by \GP{} and a smooth Gaussian density, the discretization error scales as $(\Delta y / \sigma_y)^2$~\cite{BirdsallLangdon1985}, and requiring it to be small gives
\begin{equation}\label{eq:cic_criterion}
\frac{\Delta y}{\sigma_y^*} \leq \frac{1}{N_0},\qquad \frac{2\,c_y\,\sigma_y^*}{n_y\,\sigma_y^*} \leq \frac{1}{N_0}, \qquad n_y \geq 2\,c_y\,N_0.
\end{equation}
Because the grid extent scales with $\sigma_y^*$, the beam size cancels and the required $n_y$ is independent of $\epsilon_y^*$. With $N_0 \sim 4$--$10$ and $c_y = 20$, this gives $n_y \sim 160$--$400$ for an undisrupted beam.

The initial numerical configurations of \cref{tab:code_comparison} satisfy this criterion. Nevertheless, \cref{fig:InstabilityPlot} shows increasing sensitivity to $n_y$ as $\epsilon_y^*$ falls. The resolution must therefore be set by a smaller scale generated during the beam-beam interaction.

That scale is set by the pinch. When the vertical disruption $D_y$ defined in \cref{eq:Dy} is large, the beam is focused to a minimum vertical size $\sigma_y^{\text{min}} \ll \sigma_y^*$ during the crossing, and it is in this pinched region that the majority of the luminosity is generated. We define the vertical compression factor
\begin{equation}\label{eq:compression}
R(D_y) \;\equiv\; \frac{\sigma_y^*}{\sigma_y^{\text{min}}} .
\end{equation}
Standard pinch parameterizations~\cite{ChenYokoya1988,Schulte1996} describe the size averaged over the crossing, whereas the grid must resolve the beam at its thinnest.

We model the pinch as a linear focusing channel. Near the axis, the opposing bunch acts as a lens whose strength scales locally as $K_y \propto [\sigma_y(\sigma_x + \sigma_y)]^{-1}$, with an overall normalization proportional to $D_y/\sigma_z^{2}$. The incoming beam is already converging toward its nominal waist at the interaction point, so its vertical envelope is initialized at $s=-3\,\sigma_z$, where the beam-beam field is negligible, using the free-drift value $\beta_y(s)=\beta_y^*+s^2/\beta_y^*$.

The crossing contains several successive compressions. The linear envelope predicts increasingly narrow waists, but in the nonlinear field off-axis particles oscillate at different frequencies and broaden the later compressions. We therefore identify $\sigma_y^{\text{min}}$ with the first local minimum of $\beta(s)$, which gives, over the disruption range of this work,
\begin{equation}\label{eq:R_predicted}
R(D_y) = \Lambda\,D_y^{\,q_p}, \qquad \Lambda = 1.86, \quad q_p = 0.215 .
\end{equation}
Thus, over the present disruption range, the first and deepest compression becomes narrower as $\sigma_y^{\text{min}}/\sigma_y^* \propto D_y^{-0.215}$. This is the collision-generated scale that the vertical grid must represent, so $\sigma_{\text{res}} = \sigma_y^{\text{min}}$ and the second factor of \cref{eq:ny_factors} is $R(D_y)$. $R$ quantifies no error; it rescales the length the grid must resolve from $\sigma_y^*$ to $\sigma_y^{\text{min}}$.

Both $\Lambda$ and $q_p$ are specific to this head-on geometry, which has $\beta_y^*/\sigma_z = 1.2$. The same envelope procedure can be repeated for another head-on parameter set by numerically integrating $y''+K_y(s)y=0$ with its own $\beta_y^*/\sigma_z$ and refitting over its disruption range. This would provide the corresponding pinch model, but the simulator-specific constants would still have to be established through new convergence scans.

Two effects are omitted from \cref{eq:R_predicted}: the opposing bunch is held rigid at $\sigma_y^*$ rather than pinching simultaneously, and beamstrahlung energy loss during the crossing is neglected. The latter is not expected to bias the disruption dependence of this scan, since $\sigma_x^* \gg \sigma_y^*$ keeps the beamstrahlung parameter $\Upsilon \approx 0.065$ constant while $D_y$ varies by a factor of $6.4$.

\begin{figure}
\centering
\includegraphics[width=\columnwidth]{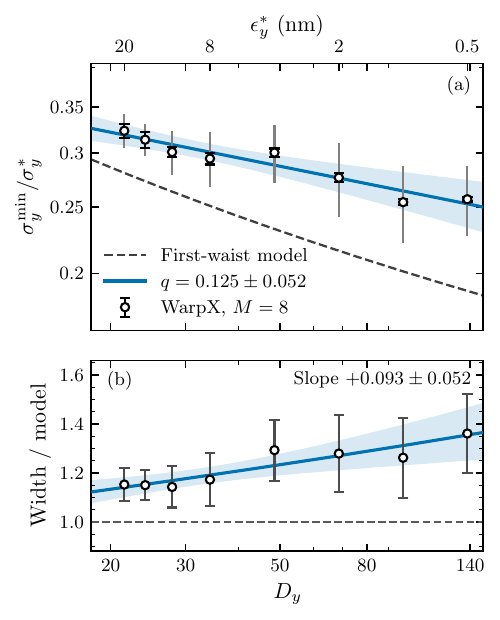}
\caption{\label{fig:core_width}(a) Minimum core width of the central longitudinal slice in \WX{}, normalized to the incoming $\sigma_y^*$, versus $D_y$. Each point is the mean over five seeds at $M=8$, i.e.\ with $n_y$ and $n_m$ both eight times their recommended values (\cref{sec:core_measurement}). Black capped bars combine the seed scatter and the Gaussian-fit uncertainty in quadrature. Grey bars, used as the fit weights, combine in quadrature the standard error of the mean and the estimator systematic, the largest shift of the mean among six core-width estimator variations evaluated on the same $M=8$ runs. The dashed curve gives the first-waist envelope prediction $1/R(D_y)$. (b) Ratio of the extracted width to that prediction, with the same relative fit uncertainties as in (a). In both panels the solid line and shaded band show the weighted log-linear fit and its $1\sigma$ uncertainty.}
\end{figure}

\Cref{fig:core_width} compares the first-waist prediction with the minimum core width extracted from \WX{}. The first waist is the deepest compression in every simulation. A weighted fit to the core widths, converged under joint refinement of $n_y$ and $n_m$ (\cref{sec:core_measurement}), gives $\sigma_y^{\mathrm{min}}/\sigma_y^*\propto D_y^{-q}$ with $q=0.125\pm0.052$. The envelope prediction, $q_p=0.215$, lies about $1.7$ standard deviations above the fitted value. The $D_y^{-1/2}$ width scaling for a longitudinally uniform bunch (\cref{eq:alpha_closed}) differs from the measured scaling by more than seven standard deviations.

Resolving $\sigma_y^{\text{min}}$ alone is not sufficient, because the grid also introduces errors in the focusing. The deposition, field solve, field differencing, force gather and, in \WX{}, filtering steps of the PIC cycle affect the force acting on the macroparticles. We represent these effects in the model by smoothing kernels that weaken the calculated focusing.

To leading order the fractional focusing error at the first waist is $\varepsilon_{\text{waist}}=\mathcal{A}_{\text{eff}}(\Delta y/\sigma_y^{\text{min}})^2$, where the simulator-specific coefficient $\mathcal{A}_{\text{eff}}$ is $0.250$ for \GP{} and $0.792$ for \WX{} (Appendix~\ref{app:kernel_moments}).

The model assumes that this error recurs at each of the $N_{\text{osc}}\propto\sqrt{D_y}$ compressions of the crossing (\cref{eq:nosc}). We take the conservative limit in which these errors accumulate coherently (Appendix~\ref{app:pass_integral}). The accumulated error must remain below $\tau_K=\tau\,\lvert d\ln\mathscr{L}/d\ln K_y\rvert^{-1}$, as set by the luminosity tolerance of \cref{eq:convergence_criterion}. This gives the number of grid cells required per pinched vertical standard deviation, the third factor of \cref{eq:ny_factors}:
\begin{equation}\label{eq:tracking}
\nu\equiv\frac{\sigma_y^{\text{min}}}{\Delta y}
\geq\left(\frac{3^{1/4}\,\mathcal{A}_{\text{eff}}}{4\,\tau_K}\right)^{1/2} D_y^{1/4}.
\end{equation}
Repeated compression therefore contributes the disruption dependence $D_y^{1/4}$, while the simulator enters only through the prefactor $\mathcal{A}_{\text{eff}}$. Removing the disruption dependence defines the simulator-specific constant
\begin{equation}\label{eq:kappa_intro}
\kappa \;\equiv\; \nu\,D_y^{-1/4} \;=\; \frac{n_y}{2\,c_y\,R(D_y)\,D_y^{\,1/4}},
\end{equation}
which is also independent of box size.

Substituting the compression \cref{eq:R_predicted} and the required $\nu$ of \cref{eq:tracking} into \cref{eq:ny_factors}, the three factors are
\begin{equation}\label{eq:ny_three}
n_y^{\text{req}} = \underbrace{2\,c_y}_{\text{box}}\;\underbrace{\Lambda\,D_y^{\,q_p}}_{R(D_y)}\;\underbrace{\kappa\,D_y^{1/4}}_{\nu} ,
\end{equation}
which combine to
\begin{equation}\label{eq:ny_law}
\boxed{
\begin{aligned}
n_y^{\text{req}}&=C_yD_y^{q_n},\\
q_n&=q_p+\tfrac14=0.465,\\
C_y&\equiv2c_y\kappa\Lambda.
\end{aligned}}
\end{equation}
The exponent is therefore the sum of the pinch contribution, $q_p=0.215$, and the repeated-compression contribution, $1/4$, giving $q_n=0.465$. The pinch contribution is tested directly against the simulated core (\cref{fig:core_width}). The repeated-compression contribution is not measured directly and is supported by consistency checks. The vertical-resolution exponents measured in both simulators agree with the derived exponent (\cref{eq:ny_fit,eq:wx_ny_fit}). The transfer tests to other head-on configurations also remain consistent with it (\cref{sec:resolution_summary}). The accumulation mechanism itself is examined in \cref{sec:decoherence}. Keeping the envelope pinch exponent $q_p=0.215$ but taking the compression counts and pass-to-pass error correlations from \WX{} gives an exponent of $0.429$. This lies within the uncertainty of the measured \WX{} exponent, $0.450\pm0.075$. With its accumulation inputs taken from simulation rather than from the coherent limit, while the pinch contribution remains the envelope prediction, the error-accumulation mechanism yields a scaling consistent with the one observed. 

The simulator-specific constant $\kappa$ is determined from the convergence scans. Because the PIC operations enter only through their second moments, $q_n$ is independent of the deposition order, field stencil, and filter at leading order in $\Delta y/\sigma_y^{\text{min}}$.

Detailed derivations of the envelope model, kernel coefficients, and single-pass error are provided in Appendix~\ref{app:model}.

Since $D_y \propto (\epsilon_y^*)^{-1/2}$ at fixed optics and $\epsilon_x^*$ by \cref{eq:Dy_flat}, the requirement scales as $n_y^{\text{req}} \propto (\epsilon_y^*)^{-0.23}$; halving $\epsilon_y^*$ therefore requires approximately $17\%$ more vertical cells.

\subsection{\label{sec:nx_derivation}Horizontal resolution: $n_x$}
 
The horizontal direction is governed by a qualitatively different regime. The horizontal disruption parameter $D_x$ of \cref{eq:Dx} depends only on the horizontal beam size, is independent of $\epsilon_y^*$ in the limit $\epsilon_y^*\ll \epsilon_x^*$, and is $D_x \approx 0.3$ at every point in the scan. Since $D_x < 1$, the beam is weakly disrupted in $x$ and by \cref{eq:phase} the accumulated phase is well below $\pi/2$, no waist is reached inside the field region, there is no repeated passage through a high-gradient core, and the horizontal size remains close to $\sigma_x^*$ throughout the collision. The incoming-beam criterion of \cref{eq:cic_criterion} therefore applies with $x$ in place of $y$, and the beam size again cancels:
\begin{equation}\label{eq:nx_req}
n_x \geq 2\,c_x\,N_0.
\end{equation}
The required $n_x$ is a constant for fixed $c_x$, independent of both $\epsilon_x^*$ and $\epsilon_y^*$. For $N_0 \sim 4$--$10$ this gives $n_x \sim 160$--$400$ with the \GP{} cut multiplier $c_x = 20$ and $128$--$320$ with the \WX{} value $c_x = 16$.
 
\subsection{\label{sec:nz_derivation}Longitudinal resolution: $n_z$}
 
The relevant longitudinal scale is the bunch length $\sigma_z$, which is fixed by the RF system and bunch-compressor optics and does not depend on the transverse emittances. Resolving this profile with the same cells-per-standard-deviation estimate gives
\begin{equation}\label{eq:nz_req}
n_z \geq 2\,c_z\,N_0.
\end{equation}
For $N_0 \sim 4$--$10$ this gives the starting estimates $n_z \sim 28$--$70$ for \GP{} ($c_z = 3.5$) and $64$--$160$ for \WX{} ($c_z = 8$).
 
This estimate does not by itself establish longitudinal convergence, because in neither simulator is the longitudinal discretization independent of the integration step. In \GP{} the substep length is $\Delta s = \Delta z/(2n_t) = c_z\sigma_z/(n_z n_t)$, so refining $n_z$ at fixed $n_t$ shortens the step in the same proportion; in \WX{} the coupling is exact, since the time step is set to $\Delta t = L_z/(2c\,n_z)$. A sweep in $n_z$ therefore tests convergence under joint refinement of the longitudinal grid and integration step. We do not derive a separate requirement on $n_t$, and treat convergence under joint refinement as the criterion, tested against an independent $n_t$ scan for \GP{} in \cref{sec:gp_tuning}.
 
\subsection{\label{sec:nm_derivation}Macroparticle count: $n_m$}
 
The grid resolution requirements derived above determine $n_x$, $n_y$, and $n_z$, but increasing the number of grid cells without a corresponding increase in the macroparticle count $n_m$ degrades the deposited charge density through shot noise. The relevant occupancy is not in the initial beam volume but in the pinched core where the luminosity is generated.
 
Both simulators represent each bunch by $n_m$ macroparticles drawn from a Gaussian distribution, \GP{} in longitudinal slices and \WX{} on a three-dimensional grid. At the incoming beam size, the expected central-cell occupancy depends only on $n_m/(n_xn_yn_z)$ and each simulator's cut multipliers. Its derivation is given in Appendix~\ref{app:occupancy}.
 
During the collision, vertical compression by the factor $R(D_y)$ concentrates the macroparticles into the pinched core. The relevant occupancy is therefore
\begin{equation}\label{eq:npinch}
\bar{n}_{\text{pinch}} = \bar{n}_{\text{cell}}(0)\cdot R(D_y) = \frac{8\,c_x\,c_y\,c_z}{(2\pi)^{3/2}}\cdot\frac{n_m\,R(D_y)}{n_x\,n_y\,n_z}.
\end{equation}
 
The relative shot noise in the deposited density scales as $1/\sqrt{\bar{n}_{\text{pinch}}}$. Since the field solver acts on $\rho_{\text{approx}}$ directly, this noise perturbs particle trajectories and can bias the luminosity. We therefore express the macroparticle requirement as a minimum pinched-core occupancy, $\bar{n}_{\text{pinch}}\geq P(D_y)$.
 
The threshold grows with disruption because steeper core gradients amplify density fluctuations, successive compressions expose particles repeatedly to those fluctuations, and shot noise breaks the up-down symmetry, seeding centroid offsets that can grow through the kink instability. At large disruption, even small offsets can reduce the luminosity~\cite{YokoyaChen_1992}. Their relative contributions are not isolated here, so the disruption dependence is parameterized empirically as
\begin{equation}\label{eq:P_Dy}
P(D_y) = P_0\,D_y^{\,s},
\end{equation}
where $P_0$ is a baseline occupancy and $s > 0$ is determined empirically from the $n_m$ convergence scans across multiple $\epsilon_y^*$ values.
 
For both simulators, substituting \cref{eq:P_Dy} into the requirement $\bar{n}_{\text{pinch}} \geq P(D_y)$ and solving for $n_m$ yields
\begin{equation}\label{eq:nm_req}
\boxed{\;n_m \geq \frac{(2\pi)^{3/2}\,P_0}{8\,c_x\,c_y\,c_z\,\Lambda}\cdot D_y^{\,s-q_p}\cdot n_x\,n_y\,n_z\;}
\end{equation}
Each simulator enters with its own cut multipliers, and $P_0$ and $s$ are determined separately from its convergence scans.
 
For $s > q_p$ the macroparticle requirement increases at low $\epsilon_y^*$. For $s = q_p$ the normalized requirement $n_m/(n_xn_yn_z)$ is independent of $D_y$, which corresponds to a constant occupancy at the incoming beam size rather than in the pinched core. A constant pinched-core threshold, $P=P_0$, corresponds instead to $s=0$, for which $n_m/(n_xn_yn_z)$ would fall as $D_y^{-q_p}$. What the $n_m$ sweeps determine directly is the slope $b = s - q_p$. The pinch enters here through $q_p$ rather than $q_n$ (\cref{eq:ny_law}), because the occupancy depends only on how many cells the core spans. Accumulation over successive compressions, which adds the quarter to $q_n$, enters the macroparticle requirement through $s$.
 
The vertical-resolution and macroparticle requirements must be satisfied simultaneously. At low $\epsilon_y^*$, both $n_y$ and $n_m$ increase.
 
\subsection{\label{sec:resolution_summary}Summary of scaling laws}
 
The asymmetry $D_y \gg 1 \gg D_x$ for C$^3$-250 flat beams means that the vertical and horizontal grid requirements are governed by different physics. In $y$, the beam-beam pinch creates sub-$\sigma_y^*$ structure that the grid must represent, and the number of compressions within a crossing grows with disruption, so the discretization error accumulates; in $x$, the beam is weakly disrupted and the grid need only represent the static initial beam size. At tuned transverse and longitudinal resolution, the macroparticle count is modeled to scale with the vertical cell count plus an additional empirical disruption-dependent noise tolerance. The longitudinal slicing $n_z$ is set by the bunch length $\sigma_z$.
 
The four scaling laws are:
\begin{align}
\label{eq:law_ny} n_y^{\text{req}} &= C_y\,D_y^{\,q_n}, & C_y &\equiv 2\,c_y\,\kappa\,\Lambda, \\[6pt]
\label{eq:law_nx} n_x^{\text{req}} &= C_x, & C_x &\equiv 2\,c_x\,N_0, \\[6pt]
\label{eq:law_nz} n_z^{\text{req}} &= C_z, & C_z &\equiv 2\,c_z\,N_0, \\[6pt]
\label{eq:law_nm} n_m^{\text{req}} &= C_m\,D_y^{\,s-q_p}\cdot n_x\,n_y\,n_z, & C_m &\equiv \frac{(2\pi)^{3/2}\,P_0}{8\,c_x\,c_y\,c_z\,\Lambda}.
\end{align}
The exponents $q_p = 0.215$ and $q_n = 0.465$ are fixed by the model, whereas the macroparticle exponent $s$ is determined empirically. In \cref{eq:law_nm}, $D_y$ varies with $\epsilon_y^*$ across the emittance scan, $n_y$ is set by \cref{eq:law_ny}, and $n_x$ and $n_z$ are held at their tuned values, so the vertical and macroparticle requirements are evaluated consistently. The factor $n_x\,n_y\,n_z$ is the cell count at which the occupancy criterion is evaluated, so if $n_x$ is instead allowed to vary while $\epsilon_y^*$, $n_y$, and $n_z$ are held fixed, the law predicts $n_m^{\text{req}} \propto n_x$. The constants $C_x$, $C_z$, $\kappa$, and $C_m$, together with $s$, are simulator-specific.

The applicability of these requirements beyond the C\textsuperscript{3}-250 beam family was also tested. Specifically, the convergence extraction was repeated for head-on configurations spanning $D_y=25$--$65$ and for configurations at fixed $D_y$ that varied $D_x$, $A_x=\beta_x^*/\sigma_z$, and $A_y=\beta_y^*/\sigma_z$. All simulations were performed with the same \GP{} and \WX{} versions as in the rest of this paper, and with beamstrahlung turned off.
The vertical requirement remained consistent with $n_y^{\rm req}\propto R(D_y,A_y)D_y^{1/4}$, with all deviations below $1.2\sigma$. Changing $D_x$ by a factor of two or $A_x$ from $120$ to $40$ produced no deviation larger than $1\sigma$ in either requirement. At fixed $D_y=35$, however, the macroparticle requirement scaled approximately as $A_y^{1.6\pm0.4}$ in \WX{} and $A_y^{1.1\pm0.3}$ in \GP{}. The $D_y$-only macroparticle law should therefore be regarded as conditional on the C\textsuperscript{3}-250 value $A_y=1.2$, rather than as a universal scaling.

\section{\label{sec:tuning and validation}Recommended Numerical Configurations and Scaling-Law Validation}
 
The laws of \cref{eq:law_ny}--\eqref{eq:law_nm} fix the disruption dependence of each requirement but leave a small number of constants free. We define tuned numerical configurations for both simulators: the \GP{} requirements are inferred from Richardson fits~\cite{RichardsonGaunt1927}, whereas the \WX{} requirements are determined by directly reaching stable luminosity values. We then compare the luminosity predictions obtained with the recommended and initial numerical configurations.
 
To determine the constants in \cref{eq:law_ny}--\eqref{eq:law_nm}, we performed an iterative convergence study with 15 independent seeds per configuration. In the $n_m$ sweeps the grid was held fixed. We apply the convergence criterion of \cref{eq:convergence_criterion} to each parameter sweep.
 
Both simulators use this criterion, but differ in how $\mathscr{L}_\infty$ is obtained. For a grid scan, $\mathscr{L}_\infty$ is the limiting luminosity at the macroparticle density used in that scan. Separate $n_m$ scans then determine whether the grid is populated sufficiently. For \GP{}, $\mathscr{L}_\infty$ is extrapolated from a Richardson fit to each sweep because the asymptotic region is generally beyond the available runtime. For \WX{}, it is obtained directly after increasing the numerical resolution until the luminosity becomes stable, and $n^{\text{req}}$ is bracketed between the last resolution falling short of the $\tau$ threshold and the first to meet it. The procedures used to extract $n^{\text{req}}$ and its uncertainty for both simulators are detailed in Appendix~\ref{app:method}. Figures display the seed-to-seed standard deviation, whereas all weights, covariances, and $\chi^2$ values of the luminosity fits use the standard error on the mean.
 
\subsection{\label{sec:gp_tuning}Tuning \GP{} Simulation Parameters}
 
Each \GP{} sweep is fitted with a Richardson expansion of~\cref{eq:richardson}, from which $\mathscr{L}_\infty$ and $n^{\text{req}}$ are obtained. The determination proceeds in four steps: we first establish the macroparticle scaling, then fix the horizontal and longitudinal resolutions, test the vertical-resolution law, and finally combine these results into recommended configurations.
 
Starting from the \GP{} values used in the previous C\textsuperscript{3} studies (see \cref{tab:code_comparison}) at $\epsilon_y^* = 8$\,nm, we swept $n_x$, $n_y$, and $n_z$, scaling $n_m$ with the total cell count. An initial iteration, in which each parameter is updated to the smallest value satisfying the $5\%$ criterion, gives the provisional configuration $(n_x,n_y,n_z,n_m) = (512,\,512,\,64,\,100\text{k})$. It is used only to initialize the scaling scans: the dedicated studies below determine the final requirements.
 
We first determine how the macroparticle requirement grows with disruption. We swept $n_m$ at seven vertical emittances $\epsilon_y^* \in \{0.5, 1, 2, 4, 8, 12, 20\}$\,nm, with $n_x = 512$, $n_z = 64$, and $n_y$ set by \cref{eq:ny_law}. The expected dependence is $n_m^{\text{req}} \propto D_y^{\,s-q_p}n_xn_yn_z$, where the pinch exponent $q_p$, rather than the resolution exponent $q_n$, enters the occupancy.
 
\begin{figure}
\centering
\includegraphics[width=\columnwidth]{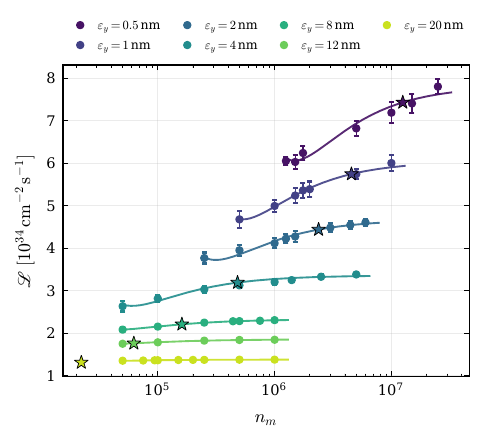}
\caption{\label{fig:L_vs_nm}Mean \GP{} luminosity as a function of macroparticle count $n_m$ for seven vertical emittances, at fixed $(n_x, n_z) = (512, 64)$ and with $n_y$ set by \cref{eq:ny_law}. Each point is averaged over 15 seeds. The displayed error bars are the seed-to-seed standard deviations, while the fits are weighted by the standard errors on the means because the mean luminosities are used to determine $n_m^{\text{req}}$. Solid curves are Richardson fits, with $k$ selected separately for each sweep. Stars mark $n_m^{\text{req}}(\epsilon_y^*)$, the minimum resolution beyond which the fitted curve remains within $\tau = 5\%$ of the converged luminosity $\mathscr{L}_\infty$.}
\end{figure}

\Cref{fig:L_vs_nm} shows the mean luminosity as a function of $n_m$ for each emittance. The approach to the converged luminosity $\mathscr{L}_\infty$ slows dramatically at low $\epsilon_y^*$: at $\epsilon_y^* = 20$\,nm the luminosity is converged by $n_m \sim 10^5$, whereas at $\epsilon_y^* = 0.5$\,nm it is still rising at $n_m \sim 10^6$. For each emittance, $n_m^{\text{req}}(\epsilon_y^*)$ is the minimum macroparticle count satisfying the convergence criterion, defined by the last crossing of the $\tau = \pm 5\%$ band around $\mathscr{L}_\infty$, beyond which the Richardson fit remains within the band.
 
\begin{figure}
\centering
\includegraphics[width=\columnwidth]{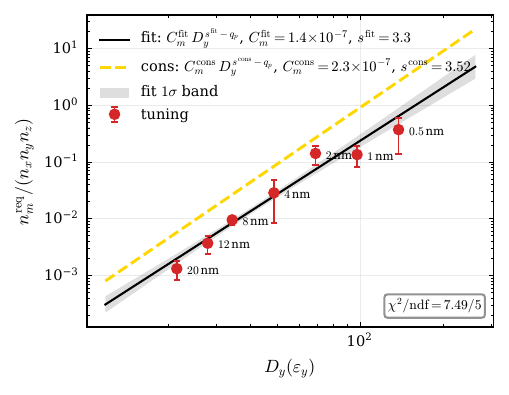}
\caption{\label{fig:s_tuning}Normalized macroparticle requirement $n_m^{\text{req}}/(n_x n_y n_z)$ versus vertical disruption parameter $D_y$ for \GP{} at seven emittances. Error bars show the three-term uncertainty budget $\sigma_{\text{tot}}$ on $\ln n_m^{\text{req}}$. The solid line is a weighted power-law fit $C_m^{\text{fit}}\,D_y^{\,s^{\text{fit}}-q_p}$ with $C_m^{\text{fit}} = 1.4\times10^{-7}$ and $s^{\text{fit}} = 3.330 \pm 0.250$ ($\chi^2/\text{ndf} = 7.49/5$); the shaded band is the propagated $1\sigma$ statistical uncertainty from the joint $(a,b)$ covariance, and does not include the systematic from the assumed leading order, which is given in the text. The dashed line is the conservative requirement curve $C_m^{\text{cons}}\,D_y^{\,s^{\text{cons}}-q_p}$ with $C_m^{\text{cons}} = 2.305\times10^{-7}$ and $s^{\text{cons}} = 3.515$.}
\end{figure}

\Cref{fig:s_tuning} shows the normalized requirement $n_m^{\text{req}}/(n_xn_yn_z)$ and its weighted power-law fit against $D_y$. The total uncertainty $\sigma_{\mathrm{tot}}$ in $\ln n_m^{\mathrm{req}}$ combines contributions from the fit, the choice of fit window, and the selection of scan points, where the last two dominate at most emittances.
 
The weighted fit gives
\begin{equation}\label{eq:s_fit}
C_m^{\text{fit}} = 1.4\times10^{-7}, \qquad s^{\text{fit}} = 3.330 \pm 0.250,
\end{equation}
with $\chi^2/\text{ndf} = 7.49/5$ across $D_y \in [21.5,\,137.8]$. The steep growth of $n_m^{\text{req}}$ with $D_y$, far exceeding the $D_y^{-q_p}$ geometric factor from the pinched-core volume alone, reflects the increased luminosity sensitivity to shot noise at high disruption.
 
The shared leading order $p$ is quoted separately because it shifts all emittances coherently. The $p=1$ model fits the underlying sweeps more than four times better in total $\chi^2$ than $p=2$, which gives $s=2.401$. We therefore quote $s=3.330\pm0.250$ (stat.) with a one-sided fit-model uncertainty of ${}^{+0.000}_{-0.929}$.
 
The fit determines the observed disruption dependence, whereas the numerical recommendations use a curve that envelopes all extracted requirements. We therefore adopt $s^{\text{cons}} = 3.515$ and $C_m^{\text{cons}} = 2.305\times10^{-7}$; both are shown in \cref{fig:s_tuning}.
 
With the conservative macroparticle requirement established, we next determine the fixed horizontal and longitudinal resolutions. We checked $n_x$ and $n_z$ at $\epsilon_y^* = 2$, $8$, and $20$\,nm using the conservative $n_m$ requirement and \cref{eq:ny_law}. At all three emittances the luminosity enters its $5\%$ band below $n_z=64$. Because these sweeps use $n_t=6$, increasing $n_z$ from $25$ to $64$ also shortens the substep by a factor of $2.6$. An independent $n_t\in\{6,12,24\}$ scan at $8$\,nm changes the luminosity by only $0.13\%$ and places the residual bias at $n_t=6$ at $0.18\%$, confirming that the $n_z$ plateau reflects longitudinal slicing.
 
The $n_x$ sweeps are less clean. At all three emittances the luminosity is flat from $n_x \approx 128$ up to $512$--$1024$ and then drifts upward at the largest resolutions sampled, which are excluded from the fits. Therefore no strict asymptote is established within the range accessible to \GP{} and jobs beyond this limit approach run times of more than three days. The drift could come either from horizontal resolution or from macroparticle sampling on the finest grids, and we separate the two with dedicated $n_m$ sweeps at fixed $n_x$.

These sweeps were run at $\epsilon_y^* = 20$\,nm for $n_x \in \{256,\,512,\,1024,\,2048\}$, with $n_y$ and $n_z$ fixed (Appendix~\ref{app:nx_ladders}). The scans at $n_x = 256$--$1024$ converge by $n_m=10^7$ and agree within $0.54\%$; the $n_x=2048$ scan decreases through the largest $n_m$ simulated and establishes no asymptote.

Since $n_x = 256$--$1024$ converge to the same luminosity, $n_x \geq 256$ is sufficient and we adopt $n_x = 512$. Because the $n_x = 2048$ scan reaches no plateau, its behavior cannot be attributed to either the macroparticle count or the grid resolution. We assume this holds across $\epsilon_y^* = 0.5$--$20$\,nm. We therefore fix $(n_x,n_z,n_t)=(512,64,6)$ for the remaining \GP{} scans; only $n_y$ and $n_m$ vary with disruption.
 
With $n_x$ and $n_z$ fixed and $n_m$ set above its conservative requirement, we next test the predicted vertical scaling $n_y^{\text{req}}=C_yD_y^{q_n}$, with $q_n=0.465$.
 
We swept $n_y \in \{32,64,128,256,512\}$ at seven emittances from $1$ to $20$\,nm, holding $(n_x,n_z)=(512,64)$ and setting $n_m$ from the conservative requirement. At $1$\,nm the next step, $n_y=1024$, would require $2.8\times10^7$ macroparticles and exceed the three-day runtime limit; the $0.5$\,nm point, whose requirement is higher still, is excluded from this tuning.
 
\begin{figure}
\centering
\includegraphics[width=\columnwidth]{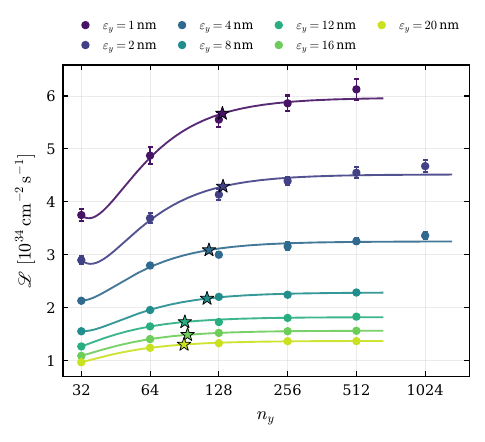}
\caption{\label{fig:L_vs_ny}Mean \GP{} luminosity as a function of vertical grid resolution $n_y$ for seven vertical emittances, with 15 seeds per point and fixed $(n_x,n_z)=(512,64)$. The baseline $n_m$ is set by the conservative form of \cref{eq:nm_req} and scaled with $n_y$ to keep the macroparticle density constant along each scan. Error bars show the seed-to-seed standard deviation; fits use the standard error on the mean. Solid curves are Richardson fits, with $k$ selected per sweep. Stars mark the minimum $n_y^{\text{req}}(\epsilon_y^*)$ satisfying the $5\%$ convergence criterion.}
\end{figure}

Along each sweep, $n_m$ exceeds its conservative requirement and is scaled with $n_y$ to keep the macroparticle density fixed. \Cref{fig:L_vs_ny} shows the resulting luminosity curves.
 
\begin{figure}
\centering
\includegraphics[width=\columnwidth]{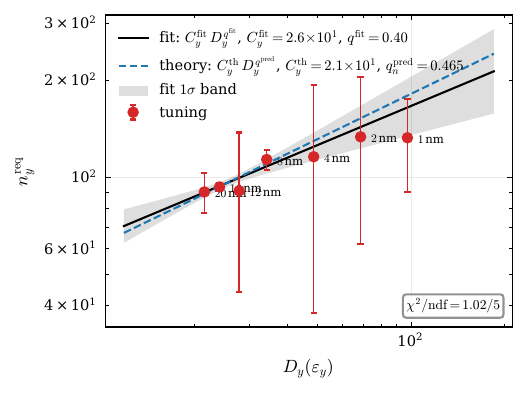}
\caption{\label{fig:ny_tuning}Vertical resolution requirement $n_y^{\text{req}}$ versus vertical disruption parameter $D_y$ for \GP{} at seven emittances, with error bars from the three-term uncertainty budget on $\ln n_y^{\text{req}}$. The solid line is the weighted power-law fit $C_y^{\text{fit}} D_y^{\,q_n^{\text{fit}}}$ with $C_y^{\text{fit}} = 26.2$ and $q_n^{\text{fit}} = 0.402 \pm 0.152$ ($\chi^2/\text{ndf} = 1.02/5$); the shaded band is the propagated $1\sigma$ uncertainty from the joint $(a,b)$ covariance. The dashed line is the fit with the exponent constrained to the predicted $q_n = 0.465$.}
\end{figure}

\Cref{fig:ny_tuning} shows $n_y^{\text{req}}$ against $D_y$. A weighted power-law fit gives
\begin{equation}\label{eq:ny_fit}
C_y^{\text{fit}} = 26.2, \qquad q_n^{\text{fit}} = 0.402 \pm 0.152,
\end{equation}
with $\chi^2/\text{ndf} = 1.02/5$ over the range used in the fit, $D_y \in [21.5,\,97.4]$.
 
Alternative weighting and point-selection treatments span $q_n=0.27$--$0.51$ (Appendix~\ref{app:robustness}). The adopted result is compatible with the predicted $q_n=0.465$ and excludes the incoming-beam prediction $q_n=0$ at $2.7\sigma$. Fixing the exponent to $0.465$ gives $C_y=21.3$ with $\chi^2/\text{ndf}=1.20/6$, so the predicted scaling describes the seven points.
 
The uncertainty is dominated by the finite depth of the sweeps and can be reduced only with substantially larger macroparticle counts.
 
Finally, we convert the fitted relations into recommended numerical configurations. For $n_y$, we use the fitted exponent and raise the normalization until all seven tuning points, including their $1\sigma$ uncertainties, lie below the requirement:
\begin{equation}\label{eq:ny_cons}
n_y^{\text{cons}} = C_y^{\text{cons}}\,D_y(\epsilon_y^*)^{\,0.402}, \qquad C_y^{\text{cons}} = 50 .
\end{equation}
\Cref{tab:ny_recommendations} evaluates \cref{eq:ny_cons} across the emittance range studied in this work, together with the corresponding macroparticle requirement from \cref{eq:law_nm} using $C_m^{\text{cons}} = 2.305\times10^{-7}$ and $s^{\text{cons}} = 3.515$.
 
\begin{table}[t]
\caption{\label{tab:ny_recommendations}Recommended \GP{} parameters as a function of $\epsilon_y^*$ for C$^3$-250 beam parameters (\cref{tab:c3_params}), at $\tau = 5\%$ tolerance, using $n_x = 512$, $n_z = 64$, and the constants $C_y^{\text{cons}} = 50$, $C_m^{\text{cons}} = 2.305\times10^{-7}$, $s^{\text{cons}} = 3.515$. The conservative requirement of \cref{eq:ny_cons} is rounded up to the nearest power of two, and $n_m^{\text{rec}}$ is then computed from \cref{eq:law_nm} at that $n_y^{\text{rec}}$. At $\epsilon_y^* = 0.5$\,nm, $n_y^{\text{rec}}$ lies outside the directly tested range of the vertical law, $D_y \in [21.5,\,97.4]$, and $n_m^{\text{rec}}$ follows from the macroparticle law, whose threshold at each emittance is obtained by Richardson extrapolation.}
\begin{ruledtabular}
\begin{tabular}{cccc}
$\epsilon_y^*$ (nm) & $D_y$ & $n_y^{\text{rec}}$ & $n_m^{\text{rec}}$ \\
\colrule
0.5 & 137.8 & 512 & $4.4\times10^{7}$ \\
1.0 & 97.4  & 512 & $1.4\times10^{7}$ \\
1.5 & 79.4  & 512 & $7.2\times10^{6}$ \\
2.0 & 68.8  & 512 & $4.5\times10^{6}$ \\
2.5 & 61.5  & 512 & $3.1\times10^{6}$ \\
4.0 & 48.5  & 256 & $7.1\times10^{5}$ \\
8.0 & 34.2  & 256 & $2.2\times10^{5}$ \\
12  & 27.9  & 256 & $1.1\times10^{5}$ \\
16  & 24.1  & 256 & $7.0\times10^{4}$ \\
20  & 21.5  & 256 & $4.8\times10^{4}$ \\
\end{tabular}
\end{ruledtabular}
\end{table}
 
At the tuned $n_x$ and $n_z$, and with $n_y$ set to $n_y^{\text{req}}$, the two resulting laws governing the \GP{} configuration are
\begin{equation}\label{eq:key_scalings}
\boxed{
\begin{aligned}
n_y^{\text{req}} &\propto \left[D_y(\epsilon_y^*)\right]^{\,0.40}, \\[2pt]
\frac{n_m^{\text{req}}}{n_xn_yn_z} &\propto \left[D_y(\epsilon_y^*)\right]^{\,3.11},\\[2pt]
n_m^{\text{req}}&\propto D_y^{3.11}n_y^{\text{req}}
\propto \left[D_y(\epsilon_y^*)\right]^{3.52}.
\end{aligned}
}
\end{equation}
These relations are established over the range used in the fit, $\epsilon_y^* \in [1,\,20]$\,nm, corresponding to the strong-disruption regime $D_y \in [21.5,\,97.4]$. Over this $20$-fold range in emittance, the recommended $n_y$ grows by a factor of two, so the \GP{} value $n_y = 512$ used in the previous C\textsuperscript{3} studies (\cref{tab:code_comparison}) meets or exceeds the requirement throughout the scan. By contrast, the recommended $n_m$ grows by a factor of about $300$ and exceeds what is computationally accessible to \GP{} below $\epsilon_y^* \approx 1$\,nm. The vertical-grid requirement therefore remains modest; populating the pinched core with sufficient macroparticles is the practical limitation at high disruption.
 
\subsection{\label{sec:warpx_tuning}Determining \WX{} Simulation Requirements}
For \WX{}, simulations reaching $n_m\sim10^8$ allow $\mathscr{L}_\infty$ to be obtained directly from stable luminosity values, with $n^{\text{req}}$ bracketed across the $5\%$ threshold.
 
An initial scan at $\epsilon_y^*=8$\,nm varied each grid dimension at constant macroparticle density and appeared to stabilize at $(n_x,n_y,n_z)=(8192,256,128)$ with $n_m=250\text{k}$. A subsequent $n_m$ scan on that grid did not converge up to $10^8$ macroparticles and decreased monotonically with $n_m$, indicating that the apparent $n_x$ dependence could instead reflect insufficient sampling as seen in \GP{}.
 
We therefore ran $n_m$ sweeps at $n_x=64$--$8192$ with $(n_y,n_z)=(256,128)$. The scans at $n_x\leq1024$ converge below $n_m=10^7$, and the results at $n_x = 256$--$1024$ agree within $1\%$; $n_x=64$ remains $5.7\%$ low. We adopt $(n_x,n_y,n_z)=(512,256,128)$ because it reaches the same luminosity as the finer converged grids by $n_m\approx10^6$. Thus, grid refinement at insufficient macroparticle density can mimic a spatial-resolution dependence.
 
Full $n_m$ scans at $20$\,nm confirm this behavior (Appendix~\ref{app:nx_ladders}). The converged luminosities at $n_x = 256$--$1024$ agree within $0.8\%$, while $n_x=64$ is $5.7\%$ low. The scans at $n_x\geq2048$ approach the same luminosity from above as $n_m$ grows and end $0.3\%$, $1.0\%$, and $2.7\%$ above it at $n_x=2048$, $4096$, and $8192$, without reaching a plateau by $n_m\approx10^8$. Over $n_x=64$--$1024$, the extracted $n_m^\textrm{req}$ exceeds the linear $n_m^\textrm{req} \propto n_x$ prediction by at most $11\%$; beyond the converged grid, at $n_x=2048$, it exceeds that prediction by at least a factor of three.
 
We use $n_z=128$ for the \WX{} scans below. In \WX{}, increasing $n_z$ also reduces the time step, so the scan tests longitudinal and temporal resolution together. At $\epsilon_y^*=1$\,nm and $n_y=n_z=512$ ($n_x=256$), the luminosity rises with $n_m$ up to $2.5\times10^7$ and levels off at $(6.9\text{--}7.0)\times10^{34}\,\mathrm{cm}^{-2}\,\mathrm{s}^{-1}$ up to $10^8$. That is within $1\%$ of the $n_z=256$ result ($n_x=256$) and $12\%$ below the $n_z=128$ result ($n_x=512$). Macroparticle sampling therefore accounts for part of the observed variation. Further study is needed to establish longitudinal and temporal convergence at this emittance.
 
\begin{figure}
\centering
\includegraphics[width=\columnwidth]{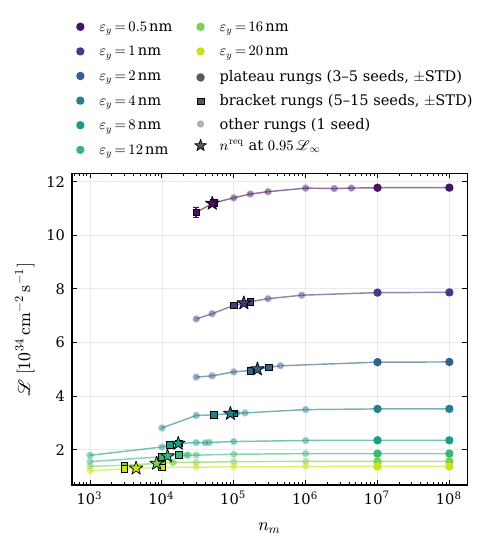}
\caption{\label{fig:wx_L_vs_nm}Mean \WX{} luminosity as a function of $n_m$ for eight vertical emittances on the updated grid $(n_x, n_z) = (512, 128)$ and with $n_y$ set by the provisional form of \cref{eq:ny_law}, normalized to $n_y=256$ at $\epsilon_y^* = 8$\,nm. Plateau scan points ($10^{7}$, $10^{8}$; circles, $3$--$5$ seeds) and bracketing scan points (squares, $5$--$15$ seeds) are drawn opaque with seed-to-seed standard deviations; single-seed scan points, which serve only to locate the bracket, are transparent. Stars mark $n_m^{\text{req}}(\epsilon_y^*)$ at $0.95\,\mathscr{L}_\infty$.}
\end{figure}

With the grid fixed, we swept $n_m=10^3$--$10^8$ at eight emittances from $0.5$ to $20$\,nm (\cref{fig:wx_L_vs_nm}). At every emittance, the luminosity differs by less than $0.5\%$ between $10^7$ and $10^8$ macroparticles, whose mean defines $\mathscr{L}_\infty$. Additional points bracket $n_m^{\text{req}}$ across the $5\%$ threshold and its uncertainty is propagated by Monte Carlo from the seed scatter at the bracket edges and $\mathscr{L}_\infty$.
 
\begin{figure}
\centering
\includegraphics[width=\columnwidth]{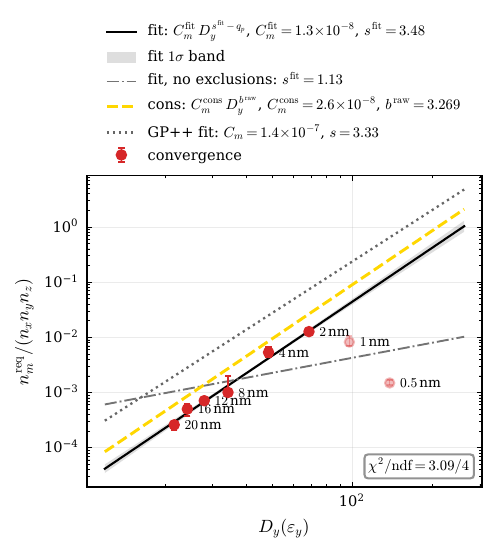}
\caption{\label{fig:wx_nm_convergence}Normalized macroparticle requirement $n_m^{\text{req}}/(n_x n_y n_z)$ versus $D_y$ for \WX{}, with statistical bars from the full-scan Monte Carlo. The solid line is the weighted fit $C_m^{\text{fit}} D_y^{\,s^{\text{fit}}-q_p}$ of \cref{eq:wx_s_fit} on the $\epsilon_y^* = 2$--$20$\,nm points, drawn across the whole range with its $1\sigma$ band; the faded, labeled points at $\epsilon_y^* = 0.5$ and $1$\,nm are excluded from the fit, and the fit including them is drawn dash-dotted. The yellow dashed line is the conservative requirement curve and the \GP{} law of \cref{eq:s_fit} is shown for comparison.}
\end{figure}

\Cref{fig:wx_nm_convergence} shows that the $2$--$20$\,nm points follow \cref{eq:law_nm}, whereas the $1$ and $0.5$\,nm requirements lie below their extrapolation. These two points are excluded from the fit and examined in \cref{sec:decoherence}.
 
A weighted power-law fit over the remaining points, $\epsilon_y^* = 2$--$20$\,nm ($D_y \in [21.5,\,68.8]$), gives
\begin{equation}\label{eq:wx_s_fit}
C_m^{\text{fit}} = 1.3\times10^{-8}, \qquad s^{\text{fit}} = 3.483 \pm 0.127,
\end{equation}
with $\chi^2/\text{ndf}=3.09/4$. Including all eight points gives $\chi^2/\text{ndf}=609.8/6$, confirming that one power law does not describe the full range. The conservative curve is raised to clear the upper bracket edge of every included point.
 
The exponent agrees with the \GP{} result at the $0.5\sigma$ level, consistent with a common sensitivity to shot noise but not identifying its numerical mechanism. The conservative curve, $n_m^{\text{req,cons}}=4.40\times10^{-1}D_y^{3.269}$, sets the recommended macroparticle counts of \cref{tab:wx_recommendations}.
 
\begin{figure}
\centering
\includegraphics[width=\columnwidth]{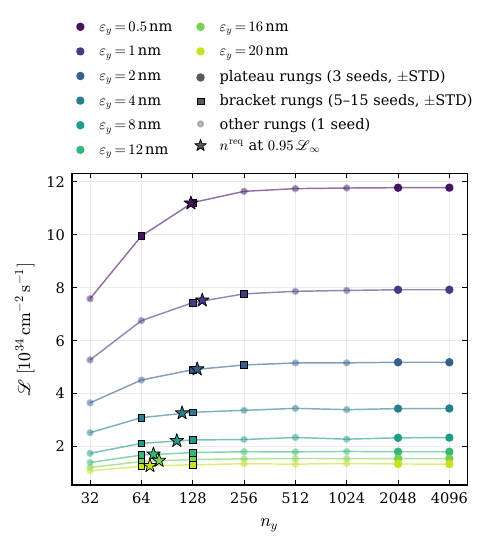}
\caption{\label{fig:wx_L_vs_ny}Mean \WX{} luminosity as a function of $n_y$ for eight vertical emittances at fixed $(n_x, n_z) = (512,\,128)$, with $n_m$ held above the extracted $n_m^{\text{req}}$ at each emittance. Plateau scan points (circles, $3$ seeds) and bracketing scan points (squares, $5$--$15$ seeds) are drawn opaque with seed-to-seed standard deviations; single-seed scan points, which serve only to locate the bracket, are transparent. Stars mark $n_y^{\text{req}}(\epsilon_y^*)$.}
\end{figure}

Finally, we swept $n_y=32$--$4096$ at fixed $(n_x,n_z)=(512,128)$ (\cref{fig:wx_L_vs_ny}). At each emittance we chose a single $n_m$ above the threshold $n_m^{\mathrm{req}}$ for luminosity stability and held it fixed throughout the $n_y$ scan. In the corresponding \GP{} scans, $n_m$ increased with $n_y$ to maintain constant macroparticle density. At every emittance the luminosity changes by less than $0.5\%$ from $n_y=2048$ to $4096$; the $5\%$ crossing and its uncertainty are obtained by the same bracketing procedure.
 
\begin{figure}
\centering
\includegraphics[width=\columnwidth]{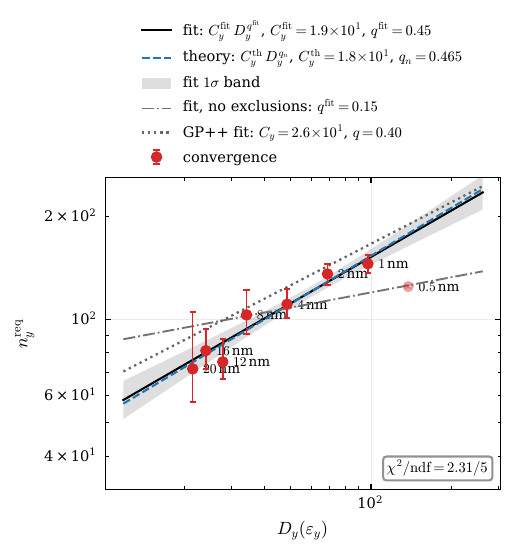}
\caption{\label{fig:wx_ny_convergence}Vertical resolution requirement $n_y^{\text{req}}$ versus $D_y$ for \WX{}. The requirements are extracted at fixed $(n_x,n_z)=(512,128)$, with $n_m$ held above $n_m^{\text{req}}$ (\cref{fig:wx_L_vs_ny}); longitudinal and time-step convergence is not established below $2$\,nm (\cref{sec:warpx_tuning}). The solid line is the weighted fit of \cref{eq:wx_ny_fit} with its $1\sigma$ band, the dashed line the constrained $q_n = 0.465$ fit, and the \GP{} law of \cref{eq:ny_fit} is shown for comparison. The faded, labeled point at $\epsilon_y^* = 0.5$\,nm is excluded from both fits; the dash-dotted line is the fit including it.}
\end{figure}

Over $1$--$20$\,nm, the weighted power-law fit of \cref{fig:wx_ny_convergence}, at fixed $n_z=128$, gives
\begin{equation}\label{eq:wx_ny_fit}
C_y^{\text{fit}} = 19.2 \pm 5.9, \qquad q_n^{\text{fit}} = 0.450 \pm 0.075,
\end{equation}
with $\chi^2/\text{ndf}=2.31/5$. The exponent agrees with the predicted $q_n=0.465$ within $0.20\sigma$ and excludes $q_n=0$ at $6.0\sigma$; fixing it to the prediction gives $C_y=18.0$. The $0.5$\,nm requirement lies a factor of $1.4$ below the fitted trend and would dominate the weighted fit, shifting it to $q_n=0.147\pm0.039$, so this point is excluded. The conservative curve retains the fitted slope with $C_y^{\text{cons}}=38.1$ and lies above all extracted requirements.
 
The two \WX{} laws are
\begin{equation}\label{eq:wx_key_scalings}
\boxed{
\begin{aligned}
n_y^{\text{req}} &\propto \left[D_y(\epsilon_y^*)\right]^{\,0.45}, \\[2pt]
\frac{n_m^{\text{req}}}{n_xn_yn_z} &\propto \left[D_y(\epsilon_y^*)\right]^{\,3.27},\\[2pt]
n_m^{\text{req}}&\propto D_y^{3.27}n_y^{\text{req}}
\propto \left[D_y(\epsilon_y^*)\right]^{3.72}.
\end{aligned}
}
\end{equation}
These relations are established over $\epsilon_y^* \in [1,\,20]$\,nm for $n_y$ and $[2,\,20]$\,nm for $n_m$. Both exponents agree with their \GP{} counterparts in \cref{eq:key_scalings} within their uncertainties, and the qualitative conclusion is unchanged across simulators: the vertical-grid requirement grows only as $D_y^{0.45}$, while the macroparticle requirement grows by a factor of about $45$ over $\epsilon_y^*=2$--$20$\,nm and limits the calculation. The normalizations are compared in \cref{sec:kappa}.

\Cref{tab:wx_recommendations} summarizes the resulting recommended \WX{} parameters.
 
\begin{table}[t]
\caption{\label{tab:wx_recommendations}Recommended \WX{} parameters as a function of $\epsilon_y^*$ for C$^3$-250 beam parameters at $\tau = 5\%$ tolerance, using $n_x = 512$ and $n_z = 128$. Values are the conservative loci evaluated at each emittance, with $n_y^{\text{rec}}$ rounded up to the nearest sampled power of two. The $n_y^{\text{rec}}$ value at $\epsilon_y^*=0.5$\,nm lies outside the fitted vertical-resolution range, while the $n_m^{\text{rec}}$ values at $0.5$ and $1$\,nm lie outside the fitted macroparticle range. These entries are conservative extrapolations of the corresponding loci, although the requirements themselves were determined directly at those emittances and lie below them.}
\begin{ruledtabular}
\begin{tabular}{cccc}
$\epsilon_y^*$ (nm) & $D_y$ & $n_y^{\text{rec}}$ & $n_m^{\text{rec}}$ \\
\colrule
0.5 & 137.8 & 512 & $4.3\times10^{6}$ \\
1.0 & 97.4  & 512 & $1.4\times10^{6}$ \\
2.0 & 68.8  & 256 & $4.5\times10^{5}$ \\
4.0 & 48.5  & 256 & $1.4\times10^{5}$ \\
8.0 & 34.2  & 256 & $4.6\times10^{4}$ \\
12  & 27.9  & 256 & $2.3\times10^{4}$ \\
16  & 24.1  & 256 & $1.4\times10^{4}$ \\
20  & 21.5  & 256 & $1.0\times10^{4}$ \\
\end{tabular}
\end{ruledtabular}
\end{table}
 
\subsection{\label{sec:kappa}Simulator Comparison: the Criterion Constant $\kappa$ and the Pinched-Core Occupancy}
 
The tests above compare the two simulators on the exponent $q_n$, which fixes how the vertical grid size requirement grows with disruption, but not on how demanding the requirement is at a given $D_y$. This can be calculated through $\kappa$, which removes code-specific box-size dependence from $C_y = 2c_y\kappa\Lambda$. $\kappa$ quantifies how finely a simulator must represent the pinched core to stay within tolerance. A simulator with a larger $\kappa$ has the more demanding vertical-resolution requirement. We evaluate the ratio of $\kappa$ values between simulators point by point from \cref{eq:kappa_intro} at the extracted requirement,
\begin{equation}\label{eq:kappa_def}
\kappa_i = \frac{n_y^{\text{req}}(\epsilon_{y,i}^*)}{2\,c_y\,R(D_{y,i})\,D_{y,i}^{\,1/4}},
\end{equation}
with each simulator taking its own $c_y$ and with $R$ obtained by integrating the envelope equation at each $D_y$ rather than from the fitted power law of \cref{eq:R_predicted}.
 
\begin{figure}
\centering
\includegraphics[width=\columnwidth]{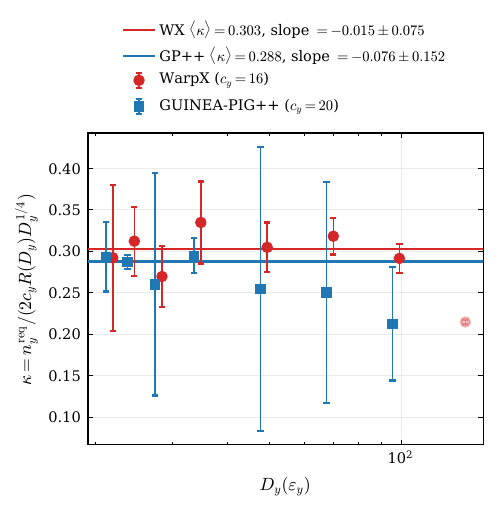}
\caption{\label{fig:kappa}The criterion constant $\kappa$ of \cref{eq:kappa_def} versus $D_y$ for both simulators, each evaluated with its own vertical cut multiplier ($c_y = 20$ for \GP{}, $16$ for \WX{}). Horizontal lines are the weighted means of \cref{eq:kappa_values}; the legend gives the fitted slope of $\ln\kappa$ against $\ln D_y$. Points are offset slightly horizontally for legibility. The $\epsilon_y^* = 0.5$\,nm \WX{} point is excluded, as in \cref{fig:wx_ny_convergence}.}
\end{figure}

\Cref{fig:kappa} shows $\kappa$ for both simulators. Each point carries the uncertainty of its $\ln n_y^{\text{req}}$, and weighting the points by its inverse square gives the means
\begin{equation}\label{eq:kappa_values}
\kappa_{GP} = 0.288 \pm 0.008, \qquad \kappa_{WX} = 0.303 \pm 0.011 .
\end{equation}
Therefore, the required number of grid cells across the pinched core, given by $\kappa D_y^{1/4}$, is between $0.6$ and $1.0$ in both simulators, so a single cell spans between one and two pinched vertical sigmas. Within our $\tau = 5\%$ criterion the instantaneous minimum need not be resolved, only tracked, which is consistent with the minimum being reached briefly and over a limited longitudinal slice of the crossing.
 
The two simulators require nearly the same $\kappa$. \WX{} is the more demanding of the two, by $5\%$, with a ratio $\kappa_{WX}/\kappa_{GP} = 1.053 \pm 0.048$ and the two simulators agreeing within $1.1\sigma$. The raw normalizations point the other way ($C_y = 19.2$ for \WX{} against $26.2$ for \GP{}) largely because the \WX{} configuration uses a shorter box than \GP{}.
 
Our model predicts a larger $\kappa_{WX}/\kappa_{GP}$ ratio than observed. The tolerance $\tau_K$ and the pass-count normalization $3^{1/4}/4$ in \cref{eq:tracking} are common to both simulators, so the ratio is set by their error budgets alone,
\begin{equation}\label{eq:kappa_ratio_pred}
\frac{\kappa_{WX}}{\kappa_{GP}} = \left(\frac{\mathcal{A}_{\text{eff}}^{\text{WX}}}{\mathcal{A}_{\text{eff}}^{\text{GP}}}\right)^{1/2} = \left(\frac{0.792}{0.250}\right)^{1/2} = 1.78,
\end{equation}
against the extracted $1.053 \pm 0.048$, a discrepancy of $15\sigma$ counting only the uncertainty of the extracted ratio; the prediction rests on an approximate kernel model whose own uncertainty is not included. The significance is dominated by the $8$ and $16$\,nm points, whose uncertainties in $\ln n_y^{\text{req}}$, $0.07$ and $0.03$, are the smallest in the set and give them $95\%$ of the \GP{} weight; without them the ratio is $1.09 \pm 0.14$, $5\sigma$ below the prediction. 

No partial budget, formulated by removing any predicted error terms from \cref{tab:kernel_budget}, approaches the extracted value, so the discrepancy cannot come from any single term. Nor does it come from the small-$\Delta y$ expansion of \cref{eq:kernel_expand}: evaluating the error exactly, from the product of the kernel transforms at $k = 1/\sigma_y^{\text{min}}$, returns the same ratio $1.78$ throughout the regime these runs occupy. The kernel budget correctly makes \WX{} the more demanding simulator but overstates the difference. This is a limitation of the model. One code-dependent effect the budget omits is grid aliasing. Its coefficients describe the average smoothing of a beam spread over many cells, where the dependence on each particle's position within its cell cancels. The pinched core spans about one cell and stays fixed relative to the grid nodes in a head-on crossing, so this position-dependent error does not cancel, and it is larger for the cloud-in-cell assignment of \GP{} than for the third-order splines of \WX{}.
 
Neither $\kappa$ drifts with disruption: weighted fits of $\ln\kappa$ against $\ln D_y$ give slopes $-0.076 \pm 0.152$ in \GP{} and $-0.015 \pm 0.075$ in \WX{}, which by construction restate the exponent fits of \cref{eq:ny_fit,eq:wx_ny_fit}.
 
The macroparticle requirement is compared in the same way. The occupancy prefactor $8c_xc_yc_z/(2\pi)^{3/2}$ of \cref{eq:ncell} is $711$ for \GP{} and $1040$ for \WX{}, so the comparable quantity is the pinched-core occupancy $\bar{n}_{\text{pinch}}$ of \cref{eq:npinch} rather than the raw $C_m$. The two simulators agree on its exponent, as noted above, but not on its size: since $R(D_y)$ is common to both, the ratio at matched $D_y$ is
\begin{equation}\label{eq:occupancy_ratio}
\frac{\bar{n}_{\text{pinch}}^{\text{GP}}}{\bar{n}_{\text{pinch}}^{\text{WX}}} = \frac{711}{1040}\cdot\frac{C_m^{\text{GP}}}{C_m^{\text{WX}}}\;D_y^{\,-0.153} = 7.4\,D_y^{-0.153},
\end{equation}
running from $4.6$ at $\epsilon_y^* = 20$\,nm to $3.9$ at $2$\,nm. \GP{} therefore needs about four times as many macroparticles per pinched cell as \WX{} to reach the same tolerance. According to these criteria, the difference between the two simulators lies primarily in the macroparticle requirement rather than in the vertical-grid requirement. Together with its better computational scaling, this is what brings the $\epsilon_y^* = 0.5$\,nm configuration within reach in \WX{} while it remains inaccessible in \GP{}. Two limitations attach to the comparison. The \GP{} transverse asymptote is not resolved within its accessible range at low emittance, so its macroparticle requirement may be understated; and the \WX{} requirement flattens below $\epsilon_y^* = 2$\,nm rather than continuing to follow the power-law extrapolation, so the law overstates the \WX{} macroparticle requirement there. Both factors would contribute to a larger $\frac{\bar{n}_{\text{pinch}}^{\text{GP}}}{\bar{n}_{\text{pinch}}^{\text{WX}}}$ ratio than reported.
 
The difference in charge deposition provides one possible explanation for the gap. A macroparticle in \GP{} is spread over $2\times2\times1 = 4$ cells by the transverse CIC and nearest-slice assignment, while one in \WX{} is spread over $4^3 = 64$. The density the solver reads in any one cell is therefore a weighted average, whose shot noise is that of an unweighted count over $[\Delta\!\int S^2\,dy]^{-1}$ cells per axis, with $S$ the assignment function of \cref{eq:kernel}: $(3/2)^2 = 2.25$ in \GP{} and $(315/151)^3 = 9.1$ in \WX{}. Shot noise is the fluctuation in that count and is matched between the simulators when the same number of macroparticles falls within their averaging volumes. Thus, a simple averaging-volume argument predicts that \GP{} would require four times the macroparticle occupancy, consistent with the extracted factor of $3.9$--$4.6$. This comparison is suggestive rather than causal, establishing this would require changing the charge deposition order of either simulator.
 
\subsection{\label{sec:core_measurement}Direct Simulation Evaluation of the Pinched Core}
 
Both sets of numerical requirements rest on the same hypothesis: the vertical requirement is set by the transverse scale of the pinched core, and this scale follows the first-waist compression $R(D_y)$ of \cref{eq:R_predicted}. Luminosity-convergence scans test this hypothesis only indirectly: different mechanisms could produce the same disruption dependence. The direct test in \cref{fig:core_width} instead compares the core size extracted from simulations with the envelope integration that produced \cref{eq:R_predicted}.
 
To test the numerical convergence of the core width, we scaled the vertical grid resolution and macroparticle count together, taking $(n_y,n_m)=M(n_y^{\mathrm{rec}},n_m^{\mathrm{rec}})$ for $M=1,2,4,8$ at each of the eight emittances in \cref{tab:wx_recommendations}. The horizontal and longitudinal resolutions were held at their recommended values, $(n_x,n_z)=(512,128)$, so this scan tests joint refinement of the vertical grid and macroparticle count only, not the longitudinal resolution or the time step. The mean core width changed by less than $2\%$ between $M=4$ and $M=8$ at every emittance. At $\epsilon_y^*=12$, $16$, and $20$\,nm, a further doubling to $M=16$ changed the width by at most $0.3\%$. We therefore use the $M=8$ widths, averaged over five seeds at each emittance, in \cref{fig:core_width}. Because a particle's focusing depends on how much of the opposing bunch it has already traversed, each longitudinal slice pinches to a different depth at a different time, and the head and tail barely pinch at all. We therefore analyze a single central slice. At each time step, the macroparticle positions within $|z - \bar{z}| < 0.1\,\sigma_z$ of the bunch center are histogrammed in $y - \bar{y}$ and a Gaussian is fitted to the bins above $20\%$ of the peak, discarding the large-amplitude particles that lie outside the core. The minimum width over the collision is extracted separately for each beam, and the two minima are then averaged. The study could not be replicated in \GP{} because this diagnostic requires grid densities several times larger than $n_y^{\text{req}}$, which are not computationally accessible.
 
The first-waist assumption used in our model (\cref{sec:ny_derivation}) was supported by the simulations. In every run the deepest compression was the first one, and it occurred progressively earlier as $D_y$ increased. The later compressions appear in the simulated crossing as successively shallower dips.
 
The $M=8$ core widths lie above the first-waist envelope prediction throughout the scan (\cref{fig:core_width}). Refinement narrows the extracted core most at low $D_y$, lowering the fitted disruption exponent. At $\epsilon_y^*=20$\,nm, the original core-width runs give a core $8.2\%$ wider than at $M=8$, while their luminosity is only $2.5\%$ lower.

The fit uses macroparticle positions rather than the deposited density, but those positions are advanced by grid-computed forces, so the extracted width is not free of grid error. Its stability is instead established by the joint refinement of $n_y$ and $n_m$ described above.

Multiple factors may contribute to the offset between the simulated and predicted values of the core size. The envelope model assumes every particle feels the same focusing strength, so all reach their narrowest point at the same instant and the distribution has a single well-defined waist. The real field grows linearly only near the axis and weakens further out, so particles at large amplitude oscillate more slowly than those near the axis, the beam never contracts all at once, and the narrowest width it attains is wider than the model's minimum. A Gaussian fitted to a core whose outer particles feel the weakening field will also read slightly wide, so part of the offset is a property of the observable rather than of the beam. Holding the opposing bunch rigid acts in the opposite direction: a bunch that pinches simultaneously focuses more strongly and would deepen the first waist. Because these effects act in opposite directions, the observed offset measures only their net effect, and does not isolate any contribution.

A weighted fit of $\ln(\sigma_y^*/\sigma_y^{\mathrm{min}})$ versus $\ln D_y$ over the eight emittances gives $q=0.125\pm0.052$ ($\chi^2/\mathrm{ndf}=0.5/6$). The fitted logarithmic slope of the width-to-model ratio is $+0.093\pm0.052$. The uncertainty is dominated by the choice of core-width estimator. Substituting the $M=16$ widths at $12$, $16$, and $20$\,nm gives $q=0.123$. The envelope model predicts $q_p=0.215$, about $1.7$ standard deviations above the measured exponent.

\subsection{\label{sec:decoherence}Per-Pass Error Correlation and the Excluded Points}
 
Three points were excluded from the \WX{} fits: $\epsilon_y^* = 0.5$\,nm in the vertical channel, and $0.5$ and $1$\,nm in the macroparticle channel. \Cref{fig:core_width} disfavors the most direct explanation, a core that shrinks less than the model prediction in that range: the extracted core width at these emittances lies on the same fitted power law within the estimator uncertainty. Another possible explanation concerns the coherent-accumulation assumption behind the $D_y^{1/4}$ factor in \cref{eq:tracking}. The model takes the coherent limit as a conservative estimate, in which the grid error recurs exactly at each pass. In terms of the mean correlation $\bar{C}$ between the error profiles of successive passes (\cref{eq:accum}), this is $\bar{C}=1$, and uncorrelated passes give $\bar{C}=0$. The correlation between deposition-error profiles can be extracted from the simulations.
 
We locate the passes as the prominent local minima of the core width. At each one we deposit the slice charge twice, on the recommended grid and on a grid refined eightfold in $y$ and averaged back onto the recommended cells. Their difference
\begin{equation}\label{eq:depo_residual}
\delta_n(y) = \rho_{\text{rec}}(y) - \rho_{\text{ref}}(y)
\end{equation}
is the deposition error committed at pass $n$. Only deposition is evaluated directly. Its correlation is used here as a proxy for that of the full grid error, an assumption not independently tested by this diagnostic. Since the grid does not move, successive $\delta_n$ are indexed by the same cells and can be compared directly. We correlate every pair $(\delta_n, \delta_m)$ within a run and average over pairs and over ten seeds to obtain $\bar{C}$. The accumulated error then grows as $N_{\text{osc}}$ for $\bar{C}=1$ and as $\sqrt{N_{\text{osc}}}$ for  $\bar{C}=0$.
 
The same waist-finding also counts $N_\text{osc}$. Over the eight emittances the count follows $N_{\text{osc}} = 0.91\,D_y^{\,0.277 \pm 0.055}$, giving approximately $2.1$ squeezes per crossing at $\epsilon_y^* = 20$\,nm and $3.7$ at $0.5$\,nm. \Cref{eq:nosc} predicts $N_{\text{osc}} = 0.419\,\sqrt{D_y}$, or $1.9$ and $4.9$ at the same two emittances: the fitted exponent is $4.1$ standard deviations below the predicted $1/2$ and the count rises more slowly with disruption than the envelope model requires, exceeding the prediction at the weakest disruption and falling below it at the strongest.
 
A squeeze is registered and added to the $N_\text{osc}$ count only if the core width dips deeply enough to stand out as a prominent local minimum, so what the waist-finder returns is the number of compressions deep enough to see rather than the number that occurred. In \cref{sec:core_measurement} we found that the successive pinches of the beams grow shallower later in time, so the later ones may therefore be harder to detect. If undercounting increases with disruption, it could reduce the extracted exponent and contribute to the discrepancy with \cref{eq:nosc}. Disruption-dependent undercounting has not been demonstrated. The observed counts therefore do not independently validate $N_{\mathrm{osc}}\propto\sqrt{D_y}$.
 
\Cref{eq:coherent} adopted $\bar{C} = 1$ as a conservative upper bound: the grid defect is deterministic, the grid does not move, and the envelope returns the beam to the same cells at each waist, so nothing in the construction randomizes the error between passes. The simulation result shows $\bar{C}$'s behavior to differ from this conservative guess. Over $\epsilon_y^* = 2$--$20$\,nm, $\bar{C}$ climbs from $-0.02$ at $20$\,nm to $+0.66$ at $2$\,nm, rising with disruption rather than holding at unity, and never approaching it.
 
The increase in macroparticle count across this range may contribute to the rise in correlation. These diagnostics use the original core-width runs ($n_y=1024$, ten seeds), with the macroparticle counts used in \cref{fig:wx_L_vs_ny}. These are held above the $n_m^{\text{req}}$ extracted on the tuning grid and rise from $10^4$ to $3.1\times10^5$ across the same range, which could reduce the random contribution and make the systematic component easier to detect.
 
Below $2$\,nm the trend reverses: $\bar{C}$ falls to $+0.27$ at $1$\,nm and $+0.36$ at $0.5$\,nm. Dilution in macroparticle density cannot account for this, since $n_m$ continues rising to $2.5\times10^{6}$ at these points. As discussed in \cref{sec:core_measurement}, the focusing field is linear only near the axis unlike in our model, so particle phases spread with every pass, and the profile arriving at the third or fourth squeeze is rearranged enough that errors in the same part of the beam do not correlate. This result suggests that the profile remains more strongly correlated through the first few compressions and becomes increasingly rearranged at later ones.
 
Although the extracted correlation changes substantially over $\epsilon_y^* = 2$--$20$\,nm, its effect on the inferred exponent is modest. Since $\nu$ scales as the square root of the accumulated error, an accumulation factor $E$ of \cref{eq:accum} that varies with disruption gives
\begin{equation}\label{eq:qn_general}
q_n = q_p + \tfrac{1}{2}\,\frac{d\ln E}{d\ln D_y},
\end{equation}
which reduces to $q_p + 1/4$ for $E = N_{\text{osc}}$. Substituting the extracted $\bar{C}$ and $N_{\text{osc}}$ into \cref{eq:accum,eq:qn_general}, with the envelope value $q_p=0.215$, across $\epsilon_y^* = 2$--$20$\,nm gives $q_n = 0.429$, compared with $0.465$ in the coherent limit; both are consistent with the \WX{} result $q_n = 0.450 \pm 0.075$. Using instead the measured core exponent $q=0.125\pm0.052$ gives $q_n=0.339\pm0.060$ ($0.375$ in the coherent limit), $1.2\sigma$ ($0.8\sigma$) below the measured $0.450\pm0.075$. The extracted resolution exponent does not distinguish between these two accumulation estimates over $\epsilon_y^* = 2$--$20$\,nm. This tests only the accumulation assumption and does not independently determine $q_n$ or exclude under-resolution from effects outside the model.
 
For the points below $2$\,nm, the reduced correlation predicts lower $n_y^{\mathrm{req}}$ and $n_m^{\mathrm{req}}$ values. Changing from coherent accumulation, $E=N_{\mathrm{osc}}$, to uncorrelated accumulation, $E=\sqrt{N_{\mathrm{osc}}}$, reduces the accumulation contribution to $q_n$ from $1/4$ to $1/8$, allowing the same tolerance to be reached with a coarser grid and fewer macroparticles.
 
The extracted $\bar{C}$ predicts where these points should fall. Evaluating \cref{eq:accum} at each point's own $\bar{C}$ and $N_{\text{osc}}$ and comparing against the accumulation the fitted law assumes, the vertical requirement should sit $8\%$ low at $1$\,nm and $6\%$ low at $0.5$\,nm. The observed $\kappa$ departs by $-4\%$ and $-29\%$ from the value the fitted family would give. Decorrelation therefore accounts for about a fifth of the vertical shortfall at $0.5$\,nm, while at $1$\,nm the predicted and observed departures agree within their uncertainties, which is consistent with that point being unremarkable in the vertical channel and excluded only in the macroparticle one.
 
The same estimate can be made in the macroparticle channel. The shot-noise luminosity bias per pass is modeled as falling as $\bar{n}_{\text{pinch}}^{-1}$ (Appendix~\ref{app:method}). If it accumulates over passes in the same way as the grid error, the occupancy requirement scales as $E$, where the vertical requirement scales as $E^{1/2}$, so the same decorrelation predicts a larger effect. At the extracted $\bar{C}$ and $N_{\text{osc}}$ this predicts occupancies $18\%$ and $13\%$ below the extrapolated law at $1$ and $0.5$\,nm, against observed shortfalls of $80\%$ and $99\%$. Under these assumptions, decorrelation sets the direction of the departure but accounts for only a small part of its size.
 
Decorrelation alone therefore does not explain the excluded points. The macroparticle requirement follows from several effects acting together: the steepening field gradients in the core, the repeated passage through it, and the growth of noise-seeded centroid offsets through the kink instability (\cref{sec:nm_derivation}). Their relative weight can change with disruption, and nothing requires a single power law to describe their combination over the whole range; the change in $\bar{C}$ above $D_y \approx 70$ is direct evidence that at least one of them does change there. The macroparticle law should therefore be regarded as empirical over the fitted range $D_y \in [21.5,\,68.8]$, rather than as a universal high-disruption scaling.
 
All excluded \WX{} points lie below the adopted power law, so its extrapolation is conservative relative to the observed trend.
 
\subsection{\label{sec:tuning_results}Luminosity Predictions}
\begin{figure}[t!]
\centering
\includegraphics[width=\columnwidth]{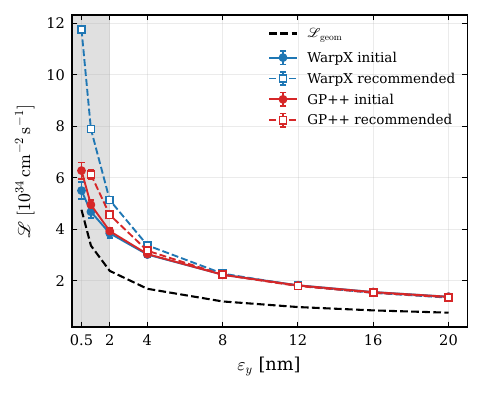}
\caption{\label{fig:wx_comparison_L}Luminosity versus vertical emittance for the recommended and initial \WX{} and \GP{} configurations, compared with the geometric luminosity $\mathscr{L}_{\text{geom}}$ (dashed). Initial runs use the configurations of \cref{tab:code_comparison}; recommended runs use \cref{tab:wx_recommendations} for \WX{} and \cref{tab:ny_recommendations} for \GP{}. Error bars are seed-to-seed standard deviations. No recommended \GP{} point exists at $\epsilon_y^* = 0.5$\,nm, where the required macroparticle count is not accessible. The shaded region, $\epsilon_y^*<2$\,nm, marks where the recommended \GP{} macroparticle count exceeds the largest count simulated in its $n_m$ scan.}
\end{figure}

\Cref{fig:wx_comparison_L} compares the luminosity obtained with the recommended numerical configurations with that obtained using the initial configurations of \cref{tab:code_comparison}. The geometric luminosity, $\mathscr{L}_{\text{geom}}=n_bf_rN_e^2/(4\pi\sigma_x^*\sigma_y^*)$, is also shown to separate the expected geometric increase from the additional enhancement produced by beam-beam focusing. All results are means over 15 independent seeds.

At low vertical emittance, the recommended numerical configurations predict higher luminosity than the initial configurations. In \WX{}, the mean luminosity at $\epsilon_y^*=0.5$\,nm increases from $5.50$ to $11.76\times10^{34}$\,cm$^{-2}$\,s$^{-1}$, a factor of $2.14$, and at $1$\,nm from $4.68$ to $7.89\times10^{34}$\,cm$^{-2}$\,s$^{-1}$, a factor of $1.69$. In \GP{}, the lowest vertical emittance for which a recommended configuration is computationally accessible is $1$\,nm, where the luminosity increases from $4.95$ to $6.13\times10^{34}$\,cm$^{-2}$\,s$^{-1}$, a factor of $1.24$. The \WX{} results directly demonstrate that the initial configuration underestimates the luminosity at high disruption. The \GP{} result shows the same trend at $1$\,nm, although its recommended macroparticle count is obtained by extrapolation rather than from a directly reached convergence threshold.
 
The initial configurations remain adequate where their numerical parameters satisfy the derived requirements. For $\epsilon_y^* \geq 8$\,nm, changing from the initial to the recommended configuration shifts the mean luminosity by less than $5\%$ in either simulator, with differences ranging from $2.6\%$ lower to $1.7\%$ higher. Substantial differences first appear when the initial macroparticle count falls below the conservative requirement $n_m^{\mathrm{req,cons}}(\epsilon_y^*)$. This associates the onset of the luminosity bias with insufficient sampling of the pinched core.
 
The enhancement factor $H_D=\mathscr{L}/\mathscr{L}_{\text{geom}}$ isolates the luminosity increase produced by the beam-beam interaction. With the initial configurations, $H_D$ decreases toward low emittance: from $1.83$ at $\epsilon_y^*=20$\,nm to $1.16$ at $0.5$\,nm in \WX{}, and from $1.82$ to $1.32$ in \GP{}. This decrease is inconsistent with the stronger pinch expected as the disruption increases. Since the compression factor $R(D_y)=\sigma_y^*/\sigma_y^{\mathrm{min}}$ grows with $D_y$, the luminosity enhancement should also increase as $\epsilon_y^*$ decreases. The recommended \WX{} configuration restores this trend: $H_D$ rises from $1.78$ at $20$\,nm to $2.35$ at $1$\,nm and $2.48$ at $0.5$\,nm. In \GP{}, the recommended configuration removes most of the decline, but $H_D$ remains between $1.80$ and $1.92$ and does not continue to rise below $2$\,nm. The two simulators therefore give similar enhancement factors at $\epsilon_y^*\geq8$\,nm and separate at $4$\,nm and below.
 
With exactly centered beams, the falling $H_D$ obtained with the initial configurations is consistent with insufficient numerical resolution. Yokoya and Chen describe the same behavior at large disruption: a small asymmetry lowers the luminosity, whereas exactly symmetric collisions give an $H_D$ that rises monotonically with disruption~\cite{YokoyaChen_1992}. In a centered simulation, macroparticle noise supplies that asymmetry (\cref{sec:nm_derivation}), and the strength of this effect may explain why the macroparticle requirement grows much faster with $D_y$ than the vertical-resolution requirement. The flatter \GP{} response below $2$\,nm may reflect residual under-resolution, since its macroparticle requirement there is not established from a directly reached convergence threshold. Real beams are never exactly centered, so converged luminosities are upper values for perfectly aligned collisions.

To test whether this numerical sensitivity also appears in a different linear-collider configuration, we repeated the published CLIC luminosity-versus-vertical-offset scan~\cite{Gohil2018CLIC} using \GP{} and Gaussian beams constructed from the reported CLIC 380\,GeV parameters. The nominal-beam curve is stable with $10^5$ macroparticles, whereas the lower-emittance ideal-beam points near zero offset require approximately $10^6$ to reproduce the published shape. The comparison tests the offset dependence rather than the absolute luminosity normalization, since the reference uses PLACET-tracked beams.
 
\begin{figure}[t!]
\centering
\includegraphics[width=\columnwidth]{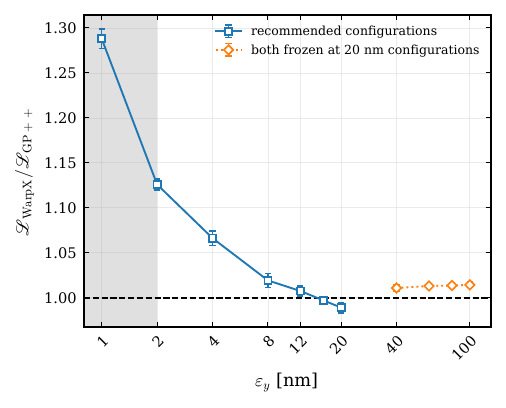}
\caption{\label{fig:code_ratio}Ratio of the \WX{} to \GP{} mean luminosity versus vertical emittance, each point the ratio of 15-seed means with its standard error. Squares ($1$--$20$\,nm): each simulator at its recommended configuration. Diamonds ($40$--$100$\,nm): both simulators frozen at their recommended $20$\,nm configurations. The dashed line marks unity. No recommended \GP{} point exists at $\epsilon_y^*=0.5$\,nm. The shaded region, $\epsilon_y^*<2$\,nm, marks where the recommended \GP{} macroparticle count exceeds the largest count simulated in its $n_m$ scan.}
\end{figure}

We extended the comparison to $\epsilon_y^*=100$\,nm to test the numerical configurations at lower disruption. For a controlled comparison, the parameters of both simulators were held at their recommended $20$\,nm values. These frozen-configuration simulations agree to better than $1.5\%$ over $40$--$100$\,nm (\cref{fig:code_ratio}). In a separate test, extending the \WX{} scaling law to this range gives luminosities a few percent below the frozen-configuration results and increases the seed-to-seed scatter from approximately $1\%$ to $6\%$. At low disruption, the extrapolated macroparticle count becomes too small to sample the bunch adequately, even though it satisfies the fitted power law. The frozen configuration is therefore the more reliable extension beyond the range used to derive the scaling.
 
Over $\epsilon_y^*=8$--$20$\,nm, where both simulators use their recommended configurations, the ratio of the \WX{} to \GP{} luminosity lies between $0.98$ and $1.02$. Both reproduce the published C$^3$-250 PS1 luminosity of $1.35\times10^{34}$\,cm$^{-2}$\,s$^{-1}$ (\cref{fig:wx_comparison_L}). At higher disruption, the ratio increases to $1.07$ at $4$\,nm, $1.13$ at $2$\,nm, and $1.29$ at $1$\,nm. At $1$\,nm, interpretation of the luminosity ratio is limited by the extrapolated \GP{} macroparticle requirement and by the sensitivity of the \WX{} luminosity to longitudinal resolution (\cref{sec:warpx_tuning}).

To investigate the origin of the difference, we altered the \WX{} field solve and charge deposition separately while leaving the other numerical choices unchanged. Over $\epsilon_y^*=8$--$20$\,nm, replacing the three-dimensional field solve with the two-dimensional slice formulation used by \GP{} changes the luminosity by at most $0.07\%$. Field-solver dimensionality therefore has no discernible effect over this range. Replacing third-order deposition with first-order deposition changes the \WX{} luminosity by less than $3\%$ and shifts the \WX{}-to-\GP{} luminosity ratio to $0.96$--$1.00$. This sensitivity shows that charge deposition affects the comparison, but it does not establish deposition order as the source of the original difference.
 
At $\epsilon_y^*\leq4$\,nm, the field-solver substitution again changes the luminosity by no more than $0.07\%$. First-order deposition lowers the \WX{} luminosity by $1$--$5\%$, reducing the \WX{}-to-\GP{} ratios at $4$, $2$, and $1$\,nm from $1.07$, $1.13$, and $1.29$ to $1.03$, $1.07$, and $1.23$, respectively. Changing the deposition order also changes the numerical conditions required for convergence, so these tests do not support a conclusion about the source of the simulator difference in the highest-disruption regime.

Both simulators include beamstrahlung. Switching it off in \WX{} at the recommended configurations lowers the luminosity by $0.4$--$0.5\%$ at every emittance, well within the $5\%$ tolerance, and leaves the seed-to-seed scatter unchanged. That the change is the same at every emittance is consistent with the beamstrahlung parameter staying near constant at $\Upsilon \approx 0.065$ across the scan (\cref{sec:ny_derivation}).
 
The seed-to-seed scatter provides an additional diagnostic of inadequate macroparticle sampling. With the initial \WX{} configuration, the relative standard deviation increases from $0.74\%$ at $20$\,nm to $2.5\%$ at $8$\,nm and $6.0\%$ at $0.5$\,nm. With the recommended configuration, it falls to $0.29\%$ at $1$\,nm and $0.10\%$ at $0.5$\,nm. In \GP{}, the reduction at $1$\,nm is more modest, from $3.9\%$ to $3.2\%$, consistent with the uncertainty in the extrapolated macroparticle requirement.
 
A controlled \WX{} test separates the effects of the vertical grid and macroparticle count. At $0.5$\,nm, increasing $n_y$ from $512$ to $2048$ while holding $n_m$ at its conservative requirement leaves the scatter unchanged at $0.10$--$0.11\%$. Reducing $n_m$ to the initial value of $10^5$, however, raises the scatter to $0.51\%$ on the same grid and to $6.0\%$ on the initial grid. The large scatter observed at low emittance is therefore predominantly a numerical sampling effect rather than an intrinsic property of the beam dynamics.
 
Small seed-to-seed scatter is not, by itself, evidence of convergence. At $\epsilon_y^*=8$\,nm, increasing the macroparticle count on a deliberately coarse $32^3$ grid reduces the relative scatter from $1.8\%$ to $0.02\%$, while the luminosity converges to a value $36\%$ below that obtained with the initial grid. The grid must resolve the pinched core and the macroparticle count must populate it adequately; both conditions are necessary for a reliable luminosity prediction.
 
\section{\label{sec:bib}Beam-Induced Backgrounds in the Low-Emittance Regime}

The recommended numerical configurations above were determined from luminosity convergence. We now examine how the \GP{} numerical configuration affects incoherent pair creation (IPC), the dominant beam-induced background, at the PS1 point and along the low-emittance extension. We take the IPC-particle yield per bunch crossing from \GP{}, separated into its Breit--Wheeler (BW), Bethe--Heitler (BH), and Landau--Lifshitz (LL) production channels.

Each particle is propagated from the interaction point through a uniform $5$\,T solenoid field. A particle is counted as reaching the detector if its helix crosses the barrel wall at $r = 14$\,mm before exiting the endcap at $|z| = 76$\,mm, the innermost tracking dimensions of a silicon detector concept.

Yields are averaged over ten seeds at four vertical emittances for both the initial configuration of \cref{tab:code_comparison} and the recommended configuration. \Cref{tab:bib_yields} collects the results.

At $\epsilon_y^*=4$, $8$, and $20$\,nm, the IPC-particle yields obtained with the two numerical configurations agree within $2\%$, consistent with the weak luminosity dependence on the numerical configuration at these emittances. At $2$\,nm, the recommended configuration produces $10\%$ more IPC particles than the initial configuration, and the relative seed-to-seed scatter decreases from $2.9\%$ to $1.4\%$, following the same trend observed for the luminosity. The remaining background properties are stable: at the same emittance, the channel composition differs between the two configurations by no more than $1.1$ percentage points, and the median transverse momentum and median polar angle by less than $2\%$. The background prediction therefore becomes sensitive to the numerical configuration in the same high-disruption regime as the luminosity prediction.

Reducing the vertical emittance raises the background, but by less than it raises the luminosity. Moving from the PS1 value of $\epsilon_y^*=20$\,nm to $2$\,nm with the recommended configuration, the IPC-particle yield per bunch crossing increases by a factor of $2.46\pm0.02$, while the number reaching the detector increases by $3.25\pm0.23$, compared with a luminosity increase of $3.37$; the ratio uncertainties propagate the standard errors of the ten-seed means, treating the two emittances as independent. The background per unit luminosity therefore falls by $27\%$ for produced IPC particles, while for those reaching the detector it falls by only $3.7 \pm 6.9\%$, consistent with no reduction, limited by the small absolute counts of $35$ to $115$ particles per crossing. This behavior is expected for a flat beam: with $\sigma_x^* \gg \sigma_y^*$, the beamstrahlung parameter is essentially unchanged across the scan ($\Upsilon \approx 0.065$), so the radiation driving pair production does not track the emittance reduction while the luminosity does. These factors refer to one bunch crossing; the low-emittance scan retains the PS1 bunch format, so they should not be interpreted as changes in background per train or per unit time for the published PS2 high-luminosity operating scenario.

The background grows without changing much in character, although a slightly larger fraction of it reaches the detector. Across the same scan the BH share falls from $57.2\%$ to $52.2\%$ while the LL share rises from $40.3\%$ to $45.6\%$, and the produced particles become marginally harder and more transverse, the median transverse momentum rising by $3\%$ and the median polar angle by $1$\,mrad. The fraction of produced IPC particles reaching the detector rises from $0.076\%$ to $0.100\%$. At $2$\,nm, the BW channel contributes $2.2\%$ of the produced IPC particles but $9\%$ of those reaching the detector. BW particles are five times more likely than BH particles to cross the barrel. The population reaching the detector is therefore not a representative sample of the particles produced at the interaction point.
 
\begin{table}[htbp]
\caption{\label{tab:bib_yields}Incoherent pair-production (IPC) particle yields per bunch crossing in \GP{}, mean $\pm$ sample standard deviation over ten seeds per row, using the numerical configuration from the previous C\textsuperscript{3} studies and the recommended configuration. ``Reaching detector'' counts IPC particles whose trajectory crosses the barrel wall in a $5$\,T field before exiting the endcap. The recommended rows use $n_x = 512$ and $n_z = 64$; $n_y$ is obtained from the conservative vertical-resolution requirement and rounded up to the nearest power of two, while $n_m$ is obtained from the conservative macroparticle requirement.}
\begin{ruledtabular}
\begin{tabular}{cccc}
$\epsilon_y^*$ [nm] & configuration & IPC particles & reaching detector \\
\colrule
2  & initial & $104{,}758 \pm 3{,}061$ & $102.1 \pm 7.2$ \\
2  & recommended & $115{,}509 \pm 1{,}578$ & $115.3 \pm 14.1$ \\
4  & initial & $86{,}768 \pm 1{,}935$ & $85.9 \pm 14.1$ \\
4  & recommended & $88{,}614 \pm 1{,}582$ & $83.7 \pm 7.4$ \\
8  & initial & $68{,}658 \pm 1{,}168$ & $65.3 \pm 6.1$ \\
8  & recommended & $68{,}134 \pm 1{,}153$ & $66.7 \pm 12.5$ \\
20 & initial & $47{,}333 \pm 579$ & $45.7 \pm 6.5$ \\
20 & recommended & $46{,}965 \pm 701$ & $35.5 \pm 6.7$ \\
\end{tabular}
\end{ruledtabular}
\end{table}
 
\section{\label{sec:conclusion}Conclusion}
Using C\textsuperscript{3}-250 parameters, we studied numerical convergence for centered, head-on collisions as the vertical emittance was reduced from $20$ to $0.5$\,nm, corresponding to $D_y=21.5$--$137.8$. Fixed numerical configurations become inadequate because the increasingly narrow pinched core must be both resolved by the grid and populated with sufficient macroparticles. We modeled the pinch with a linear envelope that follows the vertical beam size through the crossing. Taking the first compression as the relevant scale, the model predicts that the core width decreases as $D_y^{-0.215}$. In the conservative limit in which grid errors accumulate coherently, repeated compressions within a crossing add a factor $D_y^{1/4}$ to the vertical-resolution requirement, giving $n_y^{\mathrm{req}}\propto D_y^{0.465}$. In \WX{}, the first compression is the deepest at every emittance. The core widths, converged under joint refinement of the vertical grid and macroparticle count, give a disruption exponent of $0.125\pm0.052$, about $1.7$ standard deviations below the envelope prediction of $0.215$. The convergence scans over $1$--$20$\,nm give vertical-resolution exponents of $0.40$ and $0.45$ for \GP{} and \WX{}, consistent with the prediction. The empirical macroparticle requirements grow much more steeply, as $D_y^{3.52}$ and $D_y^{3.72}$, making particle statistics the dominant computational limitation at high disruption. The \WX{} macroparticle law describes $2$--$20$\,nm and, at fixed $n_z=128$, overestimates the requirement below $2$\,nm, where its longitudinal and time-step convergence has not been established.
 
Transfer tests across head-on configurations spanning $D_y=25$--$65$ support the vertical-resolution scaling when the optics-dependent pinch compression is recalculated.
The macroparticle requirement is stable under the tested $D_x$ and $A_x$ variations but scales with $A_y$. The $D_y$-only macroparticle law is therefore conditional on the C\textsuperscript{3} optics rather than universal.
 
After accounting for the simulation-box geometry, the two simulators require comparable vertical resolution, while \GP{} requires $3.9$--$4.6$ times greater macroparticle occupancy in the pinched core over $2$--$20$\,nm. Their luminosity predictions agree within $2\%$ over $8$--$20$\,nm and within $1.5\%$ over $40$--$100$\,nm when both configurations are held at their recommended $20$\,nm values. At $1$\,nm, the recommended \WX{} configuration gives a luminosity $29\%$ above the \GP{} result. This comparison is limited by the extrapolated \GP{} macroparticle requirement and the unresolved longitudinal convergence in \WX{}. A separate \GP{} check with CLIC beam parameters reproduces the published luminosity-versus-offset shape once the ideal-beam points near zero offset are simulated with approximately $10^6$ macroparticles, compared with approximately $10^5$ for the nominal beams.
 
In \GP{}, reducing the emittance from $20$ to $2$\,nm increases the incoherent-pair yield by a factor of $2.46$, compared with a luminosity increase of $3.37$, while the number reaching the detector increases by $3.25\pm0.23$. The detector-reaching estimate uses simplified particle propagation and does not replace a detector-level occupancy study. FCC-ee's crossing angle, crab-waist optics and multi-turn dynamics require different scaling laws, but the convergence strategy can be adapted.
 
\begin{acknowledgments}
This work used the resources of the SLAC Shared Science Data Facility (S3DF) at SLAC National Accelerator Laboratory. SLAC is operated by Stanford University for the U.S. Department of Energy’s Office of Science. E.N., D.N. and C.V. are supported by the U.S. Department of Energy under Contract No. DE-AC02-76SF00515. La.G. gratefully acknowledges the support of the Physics Summer Undergraduate Research Program (SURP) at Stanford University during the summer of 2024. Li.G. is supported by the Fermi National Accelerator Laboratory, managed and operated by Fermi Research Alliance, LLC under Contract No. DE-AC02-07CH11359 with the U.S. Department of Energy.
 
This research used resources of the National Energy Research Scientific Computing Center (NERSC), a Department of Energy Office of Science User Facility using NERSC award HEP-ERCAP0031191.

\end{acknowledgments}
 
\section*{Data Availability}
 
The data that support the findings of this article were generated by numerical simulations with \GP{} 1.2.2~\cite{guineacode} and \WX{} 26.06~\cite{FormentiWarpXBeamBeam2026}. Run configurations, analysis code, and extracted luminosity and beam-induced-background data for the \GP{} and \WX{} convergence studies are publicly available from Refs.~\cite{gp-calibration-code,wx-calibration-code}.
 
\section*{AI Use Disclosure}
 
During the preparation of this article, the authors used Claude Sonnet and Opus (Anthropic) and Codex (OpenAI) to assist with text editing and plot formatting. The authors reviewed and edited the material and take full responsibility for the content of the published article.
 
\appendix
 
\section{\label{app:codes}Code Implementation Details}
 
This appendix gives the field-solve and charge-deposition expressions for the two configurations summarized in \cref{tab:code_comparison}. Only the features that enter the convergence argument are discussed in \cref{sec:setup}; the remainder are collected here.
 
\subsection{\label{app:gp_impl}\GP{}}
 
\begin{figure}[htbp]
\centering
\includegraphics[width=\columnwidth]{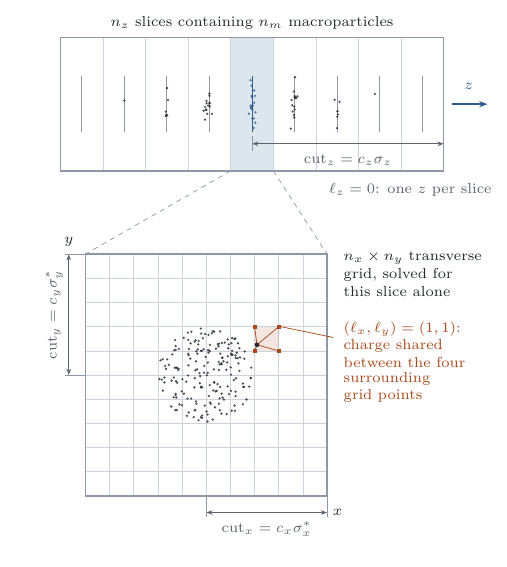}
\caption{\label{fig:gp_beam_visualisation} Discretization of the beams in \GP{}. Each bunch is divided into $n_z$ longitudinal slices, and the field is computed on a two-dimensional $n_x\times n_y$ transverse grid for each slice rather than on a three-dimensional mesh. The box indicates the simulation volume set by the half-extents $\mathrm{cut}_{x,y,z}$; $n_m$ macroparticles sample each bunch.}
\end{figure}

In \GP{}, charged particles are stored as ensembles of macroparticles on transverse grids defined on longitudinal slices, illustrated in \cref{fig:gp_beam_visualisation}. Each of the $2n_z-1$ slice-overlap intervals is divided into $n_t$ substeps, during which charge is deposited, luminosity is accumulated, the transverse fields are solved, and the particles are advanced.
 
\GP{} offers three transverse Poisson solvers, selected by its \texttt{integration\_method} option~\cite{Schulte1996}. Methods 1 and 2 are Green's-function solvers: the transverse potential is obtained by integrating the two-dimensional Green's kernel $G_{2}$ against the charge density over the slice. Both approximate this integral by treating the charge density as constant within each grid cell, leaving cell integrals of the kernel that are calculated during initialization:
\begin{equation} \label{phi approx 1}
\begin{split}
\phi(\boldsymbol{r}) &= \iint_{\text{slice}} \rho(\boldsymbol{r}')\,
   G_{2}(|\boldsymbol{r}-\boldsymbol{r}'|)\, d^{2}r' \\
&\approx \sum_{c\,\in\,\text{slice}} \rho_c
   \iint_{\text{cell }c} G_{2}(|\boldsymbol{r}-\boldsymbol{r}'|)\, d^{2}r',
\end{split}
\end{equation}
where $c$ indexes the transverse cells and $\rho_c$ is the deposited charge density in cell $c$. Method 1 evaluates this sum directly in real space, whereas method 2 evaluates the equivalent convolution using the FFT. Method 3 calculates the boundary potential from the Green's function and relaxes the slice interior using successive over-relaxation (SOR) until the discretized Poisson equation satisfies the prescribed residual tolerance. Method~2 is used in the previous C\textsuperscript{3} studies~\cite{2026JInst..2102024N} and throughout this work, except for the solver comparison. In the method~3 comparison of \cref{sec:setup}, runtime constraints limited method~3 to $n_m=10{,}000$ and made method~1 impractical, so that comparison is qualitative.
 
Each of the $n_m$ macroparticles represents $N_e/n_m$ real particles and carries charge $q_m = e N_e / n_m$. Charge is assigned to the grid by a tensor product of one-dimensional shape functions,
\begin{equation}\label{eq:rho_gp}
\rho(\boldsymbol{R}_g) = \frac{1}{V}
\sum_{p=1}^{n_m} q_m \prod_{\alpha \in \{x,y,z\}} S_{\ell_\alpha}\!\left(
\frac{R_{g,\alpha} - r_{p,\alpha}}{\Delta \alpha}\right),
\end{equation}
where $\boldsymbol{r}_p$ is the position of macroparticle $p$, $\boldsymbol{R}_g$ the position of grid point $g$, $\Delta\alpha$ the cell size along axis $\alpha$, $S_{\ell}$ a shape function of order $\ell$, and $V$ a normalizing volume. The product of the shape functions is normalized so that its sum over the grid is unity. Since \GP{} solves for the potential slice by slice, the deposited quantity is a transverse charge density within a slice and $V = \Delta x\,\Delta y$.
 
\GP{} uses first-order deposition in the transverse plane and zeroth-order deposition longitudinally, $(\ell_x,\ell_y,\ell_z)=(1,1,0)$. In the transverse plane, the assignment is cloud-in-cell: each macroparticle is shared between the four surrounding grid points, with
\begin{equation}
S_1(u) = \begin{cases} 1 - |u| & |u| < 1 \\ 0 & \text{otherwise.}
\end{cases}
\end{equation}
Longitudinally, the assignment is nearest-slice: the macroparticle's
entire charge is placed in the single slice containing it, with
\begin{equation}
S_0(u) = \begin{cases} 1 & |u| < 1/2 \\ 0 & \text{otherwise.}
\end{cases}
\end{equation}
The transverse field is formed from the potential by differencing over one cell, and the force on a macroparticle is interpolated linearly between the adjacent differences with the same cloud-in-cell weights used for deposition.
 
\subsection{\label{app:wx_impl}\WX{}}
 
In this configuration \WX{} solves the free-space Poisson problem for each species with an FFT-accelerated integrated-Green-function method~\cite{PhysRevSTAB.9.044204}. The deposited charge density is convolved with the Coulomb kernel $G(\boldsymbol{r}) = 1/(4\pi\epsilon_0 |\boldsymbol{r}|)$, integrated analytically over each cell:
\begin{equation} \label{eq:phi_wx}
\phi(\boldsymbol{R}_g) = \sum_{c} \rho_c
\iiint_{\text{cell }c} G(|\boldsymbol{R}_g - \boldsymbol{r}'|)\, d^{3}r',
\end{equation}
where the sum runs over all cells of the three-dimensional domain and $\rho_c$ is the cell-wise-constant deposited density. As in \cref{phi approx 1}, the charge density is taken as constant over each cell and only the cell integral of the kernel is required; here that integral is evaluated analytically rather than pre-tabulated.
 
The solve is performed independently for each beam, with the cell spacings entering the kernel dilated as $\Delta\alpha/\sqrt{1-\beta_\alpha^2}$ using the beam's mean velocity. This is equivalent to solving the fields in the beam frame, and the resulting laboratory-frame fields from the two beams are summed for the particle push, which uses the Vay pusher~\cite{2008PhPl...15e6701V}.
 
The structural difference from \GP{} is dimensionality: \cref{eq:phi_wx} is a three-dimensional convolution over the full domain, whereas \cref{phi approx 1} is a two-dimensional convolution within a single slice. Consequently a nonzero $E_z$ is retained, suppressed by $1/\gamma^{2}$, while $\boldsymbol{B}$ is constructed as $\boldsymbol{\beta}\times(-\nabla\phi)/c$ under the uniform-mean-velocity assumption, making $B_z$ negligible by construction.
 
\WX{} assigns charge to the grid in the same form as \cref{eq:rho_gp},
with $V = V_{\text{cell}} = \Delta x\, \Delta y\, \Delta z$, so that the
deposited quantity is a volume charge density. The deposition is
third order on all three axes with
\begin{equation}
S_3(u) = \begin{cases}
\tfrac{2}{3} - u^2 + \tfrac{1}{2}|u|^3 & |u| < 1 \\[2pt]
\tfrac{1}{6}\,(2 - |u|)^3 & 1 \leq |u| < 2 \\[2pt]
0 & |u| \geq 2 .
\end{cases}
\end{equation}
The third-order shape spreads each macroparticle over four points per axis, giving a smoother grid representation than the cloud-in-cell assignment used by \GP{}. Deposition is performed on the laboratory-frame grid, with the volume normalization applied at deposition time; the resulting nodal values are the cell-wise-constant
densities $\rho_c$ entering \cref{eq:phi_wx}.
The runs use a collocated grid (\texttt{warpx.grid\_type = collocated}), on which the field is formed from the nodal potential by a centered difference over two cells. Before the solve, the deposited charge is passed once along each axis through the bilinear filter that \WX{} applies by default.

\section{\label{app:model}Model of the Vertical Resolution Requirement}

This appendix collects the three calculations behind \cref{sec:ny_derivation}: the size of the pinched core, the second moments of the grid kernels, and the error accumulated over one pass.

\subsection{\label{app:envelope}Vertical envelope and the size of the pinched core}
 
This subsection derives the compression $R(D_y) = \sigma_y^*/\sigma_y^{\text{min}}$ of \cref{eq:compression,eq:R_predicted}, which sets the transverse scale the vertical grid must resolve in \cref{sec:ny_derivation}.
 
For an ultra-relativistic bunch the transverse force on a counter-propagating particle is, near the axis, linear in the offset~\cite{Schulte1996}. Writing $'=d/ds$ for the derivative with respect to the path length $s$ of the incoming particle, the vertical motion obeys $y'' = -K_y(s)\,y$ with
\begin{equation}\label{eq:Ky_def}
K_y(s) = \frac{4\,N_e\,r_e\,f(\zeta)}{\gamma\,\sigma_y^*\,(\sigma_x^* + \sigma_y^*)},
\end{equation}
where $f$ is the normalized longitudinal charge density of the opposing bunch. The factor $\sigma_y^*(\sigma_x^*+\sigma_y^*)$ is the flat-beam generalization of the round-beam result and reduces to it for $\sigma_x^*=\sigma_y^*=\sigma_r$, where \cref{eq:Ky_def} becomes $2N_er_ef/(\gamma\sigma_r^2)$. Because the bunches approach at relative velocity $2c$, a particle at path length $s$ from the interaction point sits at longitudinal coordinate
\begin{equation}\label{eq:zeta}
\zeta = 2s
\end{equation}
within the opposing bunch. For the equivalent flat-top profile $f = 1/(2\sqrt{3}\,\sigma_z)$, which has rms length $\sigma_z$ and full extent $2\sqrt{3}\,\sigma_z$, \cref{eq:Ky_def,eq:Dy} give the compact result
\begin{equation}\label{eq:Ky_flat}
K_y = \frac{D_y}{\sqrt{3}\,\sigma_z^{\,2}}, \qquad L = \sqrt{3}\,\sigma_z ,
\end{equation}
where $L$ is the path length traversed in the field region, half the bunch extent by \cref{eq:zeta}. \Cref{eq:Ky_flat} reproduces both standard limits: a thin lens of strength $K_yL = D_y/\sigma_z$ has focal length $\sigma_z/D_y$, and a particle entering parallel to the axis at offset $y_0$ acquires a maximum angle $|y'| = y_0\sqrt{K_y} = (y_0/\sigma_z)\sqrt{D_y/\sqrt{3}}$, both as in~\cite{Schulte1996}.
 
\Cref{eq:Ky_flat} describes a single particle launched with a given offset and angle; a beam size requires the distribution over initial angles as well. We therefore propagate the vertical Courant--Snyder parameters through the constant-$K_y$ region. With principal solutions $C(s)=\cos\phi$ and $S(s)=\sin\phi/\sqrt{K_y}$, $\phi = \sqrt{K_y}\,s$, the beta function $\beta = \beta_iC^2 - 2\alpha_iCS + \gamma_iS^2$ reduces to
\begin{equation}\label{eq:beta_phi}
\beta(\phi) = A + B\cos 2\phi + C_2\sin 2\phi,
\end{equation}
with $A = (\beta_i + \gamma_i/K_y)/2$, $B = (\beta_i - \gamma_i/K_y)/2$ and $C_2 = -\alpha_i/\sqrt{K_y}$, where $(\beta_i,\alpha_i,\gamma_i)$ are evaluated at the entrance to the field region. The extrema of \cref{eq:beta_phi} are $A \mp \sqrt{B^2+C_2^2}$, and using $\beta_i\gamma_i = 1+\alpha_i^2$,
\begin{equation}\label{eq:invariant}
A^2 - (B^2 + C_2^2) = \frac{\beta_i\gamma_i - \alpha_i^2}{K_y} = \frac{1}{K_y},
\end{equation}
so that
\begin{equation}\label{eq:beta_extrema}
\beta_{\text{min}} = A - \sqrt{A^2 - K_y^{-1}}, \qquad \beta_{\text{min}}\,\beta_{\text{max}} = \frac{1}{K_y}.
\end{equation}
 
The vertical waist is placed at the interaction point, which lies at the center of the field region rather than at its edge, so the beam is still converging when it enters. For the flat-top field, which begins at $s_i = -L/2$, drifting back from the waist gives
\begin{equation}\label{eq:init_twiss}
\beta_i = \beta_y^* + \frac{(L/2)^2}{\beta_y^*}, \qquad \alpha_i = \frac{L}{2\beta_y^*}.
\end{equation}
This is not a small correction for a linear collider, where $\beta_y^*$ is chosen of order $\sigma_z$ to limit the hourglass effect: for C$^3$-250, $\beta_y^*/\sigma_z = 1.2$, so the half-crossing $L/2 = 0.87\,\sigma_z$ is comparable to $\beta_y^*$ itself and $\beta_i$ exceeds $\beta_y^*$ by $52\%$.
 
In the strong-focusing regime $K_y\beta_i^2 \gg 1$, which holds throughout this scan ($K_y\beta_i^2 = 1.92\,D_y \geq 41$), \cref{eq:beta_extrema} expands as $\beta_{\text{min}} \simeq 1/(K_y\beta_i)$. With $\sigma_y \propto \sqrt{\beta}$ at fixed geometric emittance, $R = \sqrt{\beta_y^*/\beta_{\text{min}}}$, and substituting \cref{eq:Ky_flat,eq:init_twiss},
\begin{equation}\label{eq:beta_min_ratio}
\frac{\beta_{\text{min}}}{\beta_y^*} = \frac{1}{K_y\!\left(\beta_y^{*2} + L^2/4\right)} = \frac{\sqrt{3}}{D_y\!\left[(\beta_y^*/\sigma_z)^2 + 3/4\right]},
\end{equation}
so that $\beta_{\text{min}} \propto 1/K_y$ and, for a single waist,
\begin{equation}\label{eq:alpha_closed}
\frac{\sigma_y^{\text{min}}}{\sigma_y^*} = \frac{1}{\sqrt{\xi\,D_y}}, \qquad \xi = \frac{(\beta_y^*/\sigma_z)^2 + 3/4}{\sqrt{3}} ,
\end{equation}
which is $1.264$ for C$^3$-250. The constant depends on the optics through $\beta_y^*/\sigma_z$, so the normalization of the resolution requirement is partly a property of the collider rather than of the simulator.
 
The flat-top $f$ is a solvability device; the bunches are Gaussian in $z$, so $K_y$ varies along the crossing,
\begin{equation}\label{eq:Ky_gauss}
K_y(s) = \frac{D_y}{\sqrt{3}\,\sigma_z^{\,2}} \cdot \frac{2\sqrt{3}\,\sigma_z}{\sqrt{2\pi}\,\sigma_z}\, \exp\!\left(-\frac{2s^2}{\sigma_z^{\,2}}\right),
\end{equation}
peaking at $1.38$ times the flat-top value. \Cref{eq:Ky_gauss} admits no closed-form envelope, so $\beta(s)$ is obtained by integrating $y'' + K_y(s)\,y = 0$ numerically for the principal solutions from $s_i = -3\,\sigma_z$, with the drifted values $\beta_i = \beta_y^* + s_i^2/\beta_y^*$ and $\alpha_i = -s_i/\beta_y^*$, reducing to \cref{eq:beta_phi} for constant $K_y$. The Gaussian field has no edge: by \cref{eq:zeta} it has rms width $\sigma_z/2$ in $s$, so at $s_i = -3\,\sigma_z$ it has fallen to $e^{-18}$ of its peak and less than $10^{-9}$ of the integrated strength lies further upstream. Starting further upstream, including $s_i \to -\infty$, changes $R$ by less than $10^{-6}$.
 
The crossing contains more than one waist. The total phase accumulated in the field region is
\begin{equation}\label{eq:phase}
\Phi = \sqrt{K_y}\,L = 3^{1/4}\sqrt{D_y},
\end{equation}
which is $6.1$--$15.5$\,rad across this scan, and since $\beta$ oscillates at twice the betatron phase the beam passes through several successive compressions, their number growing as
\begin{equation}\label{eq:nosc}
N_{\text{osc}} = \frac{\Phi}{\pi} \propto \sqrt{D_y}.
\end{equation}
 
For the reason given in \cref{sec:ny_derivation}, we identify $\sigma_y^{\text{min}}$ with the first local minimum of $\beta(s)$ rather than with its global minimum, and denote the corresponding compression $R(D_y)$. Fitting a power law to the integrated envelope over the disruption range of this work returns \cref{eq:R_predicted}, $R = \Lambda D_y^{\,q_p}$ with $\Lambda = 1.86$ and $q_p = 0.215$. The exponent is softer than the $D_y^{1/2}$ of the single-waist result \cref{eq:alpha_closed} for two reasons: the Gaussian profile means that as $D_y$ rises the first waist is reached earlier, in weaker field, and the first waist occurs before the full phase $\Phi$ has been accumulated, so it does not benefit from the focusing that deepens the later ones.
 
\subsection{\label{app:kernel_moments}Second moments of the solve, field, and filter kernels}

\begin{table*}[ht!]
\caption{\label{tab:kernel_budget}Grid operations represented in the smoothing model, and the coefficient $c_k$ of the variance $m_k = c_k\,\Delta y^2$ that each adds to the effective vertical source profile. The filter is applied only in \WX{}.}
\begin{ruledtabular}
\begin{tabular}{llcc}
\textrm{Operation} & \textrm{Approximation} & \GP{} & \WX{} \\
\colrule
Deposit & Shape function of order $\ell$ deposits charge & $1/6$ & $1/3$ \\
Gather & Same shape function interpolates fields & $1/6$ & $1/3$ \\
Solve & Charge density approximated as uniform in each cell & $1/12$ & $1/12$ \\
Field & Discrete finite-difference differentiation to calculate $E_y$  & $1/12$ & $1/3$ \\
Filter & Bilinear filter pass over $\rho$ & -- & $1/2$ \\
\colrule
$\sum_k c_k$ & & $0.500$ & $1.583$ \\
\end{tabular}
\end{ruledtabular}
\end{table*}

The following derivation considers only errors introduced by grid operations; longitudinal discretization, time integration, and finite macroparticle sampling are treated separately. The box is held fixed in units of the incoming beam size, and the derivation is restricted to centered, head-on collisions. Because the kernels are symmetric and the beams are centered on the grid, grid errors preserve the up-down symmetry of the collision.

This subsection derives the coefficients of \cref{tab:kernel_budget}. Each operation is represented by a normalized symmetric kernel $W_k$. Expanding its transform,
\begin{equation}\label{eq:kernel_expand}
\hat{W}_k(k) = \int W_k(y)\,e^{-iky}\,dy = 1 - \tfrac{1}{2}\,k^2 m_k + \mathcal{O}(k^4),
\end{equation}
the first surviving correction is the second moment $m_k=\int y^2W_k(y)\,dy=c_k\Delta y^2$.

For deposition and gather, a particle is assigned to the grid by a shape function $S$ and the field is interpolated back with the same weights. The effective kernel is therefore
\begin{equation}\label{eq:kernel}
\rho_{\text{eff}} = W * \rho, \qquad W = S * S ,
\end{equation}
with second moment
\begin{equation}\label{eq:dep_moment}
m_{\text{dep}} + m_{\text{gat}} = \int y^{2}\,W(y)\,dy = 2\!\int y^{2}S(y)\,dy = \frac{\ell+1}{6}\,\Delta y^{2}.
\end{equation}
For a B-spline of order $\ell$, this gives $c_{\text{dep}}=c_{\text{gat}}=(\ell+1)/12$: $1/6$ each for the CIC deposition of \GP{} and $1/3$ each for the third-order deposition of \WX{}.

Both simulators take the deposited density as constant over each cell and integrate the Green's function over it (\cref{phi approx 1,eq:phi_wx}). Along $y$ the potential at a node is
\begin{equation}\label{eq:G_cell}
\phi_j = \sum_i q_i\,G_{\text{cell}}(y_j - y_i), \qquad G_{\text{cell}}(r) = \frac{1}{\Delta y}\int_{-\Delta y/2}^{\Delta y/2} G(r - u)\,du .
\end{equation}
Averaging $G$ across the cell is equivalent to spreading the charge of that cell uniformly over it, so the kernel is a box of width $\Delta y$, with transform $\hat{G}_{\text{cell}}(k) = \hat{G}(k)\,\operatorname{sinc}(k\Delta y/2)$ and second moment
\begin{equation}\label{eq:m_sol}
m_{\text{sol}} = \frac{1}{\Delta y}\int_{-\Delta y/2}^{\Delta y/2} y^2\,dy = \frac{\Delta y^2}{12}, \qquad c_{\text{sol}} = \frac{1}{12},
\end{equation}
the same in both simulators.

The field is formed by differencing the potential on the grid. A finite difference is a smoothed derivative: its ratio to the exact derivative is a sinc, below unity at every finite $k$. \GP{} differences over one cell,
\begin{equation}\label{eq:fd_gp}
E_y = -\frac{\phi_{j+1}-\phi_j}{\Delta y}, \qquad \frac{\hat{E}_y}{\hat{E}_y^{\text{exact}}} = \operatorname{sinc}\!\left(\frac{k\Delta y}{2}\right),
\end{equation}
and \WX{}, on its collocated grid, differences over two,
\begin{equation}\label{eq:fd_wx}
E_y = -\frac{\phi_{j+1}-\phi_{j-1}}{2\Delta y}, \qquad \frac{\hat{E}_y}{\hat{E}_y^{\text{exact}}} = \operatorname{sinc}(k\Delta y).
\end{equation}
Expanding either sinc gives $1 - k^2 m_{\text{fld}}/2$, the form of \cref{eq:kernel_expand}, with $m_{\text{fld}} = \Delta y^2/12$ in \GP{} and $\Delta y^2/3$ in \WX{}. The two-cell stencil costs four times the one-cell stencil because the moment grows as the square of the span. The linear interpolation that \GP{} then applies between adjacent differences is its cloud-in-cell gather, already counted in \cref{eq:dep_moment}. Although the \WX{} solve uses an FFT, the gradient is taken on the grid rather than spectrally, so this term does not vanish.

After deposition and before the solve, \WX{} filters the charge along each axis as
\begin{equation}\label{eq:filter}
\tilde{\rho}_j = \tfrac{1}{4}\,\rho_{j-1} + \tfrac{1}{2}\,\rho_j + \tfrac{1}{4}\,\rho_{j+1},
\end{equation}
a normalized symmetric kernel with second moment $m_{\text{fil}} = 2\times\tfrac{1}{4}\,\Delta y^2 = \Delta y^2/2$, so $c_{\text{fil}} = 1/2$, larger than the contribution from either third-order deposition or gathering alone. \GP{} applies no filter.

Because variances add under convolution, the combined grid operations yield the effective vertical source width
\begin{equation}\label{eq:sigma_eff}
\sigma_{y,\text{eff}}^{2} = \sigma_y^{2} + \sum_k m_k, \qquad m_k = c_k\,\Delta y^{2} .
\end{equation}
The coefficients sum to $\sum_k c_k = 0.500$ in \GP{} and $1.583$ in \WX{}.

For a flat beam of width $\sigma_y(s)$ at position $s$, replacing $\sigma_y$ by $\sigma_{y,\text{eff}}$ in the near-axis gradient gives
\begin{equation}\label{eq:per_pass}
\begin{aligned}
\frac{\delta K_y}{K_y}
&= \frac{K_y(\sigma_{y,\text{eff}})}{K_y(\sigma_y)} - 1 \\
&\simeq -\frac{\sum_k m_k}{2\,\sigma_y^2} \equiv -\varepsilon(s), \\
\varepsilon(s) &= \mathcal{A}_{\text{eff}}\left(\frac{\Delta y}{\sigma_y(s)}\right)^{2},
\qquad \mathcal{A}_{\text{eff}} = \frac{1}{2}\sum_k c_k .
\end{aligned}
\end{equation}
The first line is exact; the second is its leading-order expansion in $\sum_k m_k/\sigma_y^2$.

\subsection{\label{app:pass_integral}Error accumulated over one pass}

The single-pass error $\varepsilon_{\text{pass}}$ follows from the envelope of Appendix~\ref{app:envelope}. In a uniform field $\beta(\phi)$ is given by \cref{eq:beta_phi} with $\phi = \sqrt{K_y}\,s$, and one pass, from one maximum of $\beta$ to the next, spans $\Delta\phi = \pi$. Using $\varepsilon(s)=\varepsilon_{\text{waist}}\beta_{\text{min}}/\beta(s)$ and $d\psi = ds/\beta$,
\begin{equation}\label{eq:eps_pass_closed}
\begin{aligned}
\varepsilon_{\text{pass}} &= \frac{\varepsilon_{\text{waist}}\,\beta_{\text{min}}}{2\sqrt{K_y}}\int_0^{\pi}\frac{d\phi}{\beta(\phi)^2} \\
&= \frac{\pi}{2}\,\varepsilon_{\text{waist}}\,\beta_{\text{min}}\,A\,K_y \\
&= \frac{\pi}{4}\left(1+\frac{\beta_{\text{min}}}{\beta_{\text{max}}}\right)\varepsilon_{\text{waist}} ,
\end{aligned}
\end{equation}
using $\int_0^{\pi} d\phi/(A + B\cos 2\phi + C_2\sin 2\phi)^2 = \pi A/(A^2 - B^2 - C_2^2)^{3/2}$ with \cref{eq:invariant}, and $A = (\beta_{\text{min}}+\beta_{\text{max}})/2$ and $\beta_{\text{min}}\beta_{\text{max}} = 1/K_y$ from \cref{eq:beta_extrema}. In the strong-focusing regime $\beta_{\text{min}} \ll \beta_{\text{max}}$, and a pass costs $(\pi/4)\,\varepsilon_{\text{waist}}$. For the Gaussian field of \cref{eq:Ky_gauss} we evaluate the integral numerically on the integrated envelope, over the interval of betatron phase $\pi$ centered on the first waist, and obtain $\varepsilon_{\text{pass}} = 0.86\,\varepsilon_{\text{waist}}$ at $D_y = 21.5$ falling to $0.82\,\varepsilon_{\text{waist}}$ at $D_y = 137.8$. Carrying this variation through \cref{eq:tracking} changes the exponent of \cref{eq:ny_law} by $-0.014$.

Between passes, errors may partially cancel. Let $\bar{C}$ be the mean pairwise correlation between the error profiles encountered on successive passes. For $N$ passes of equal magnitude, the accumulated defect is
\begin{equation}\label{eq:accum}
\varepsilon_{\text{tot}} = \varepsilon_{\text{pass}}\,E(N,\bar{C}), \qquad E(N,\bar{C}) = \sqrt{N\left[1 + (N-1)\,\bar{C}\right]}.
\end{equation}
This ranges from $E=\sqrt{N}$ for uncorrelated profiles ($\bar{C}=0$) to $E=N$ when the same error recurs ($\bar{C}=1$). The main text uses the latter as the conservative coherent limit.

In the coherent limit, $\bar{C}=1$ and $E=N$. Setting $N=N_{\text{osc}}$ and using the single-pass result gives
\begin{equation}\label{eq:coherent}
\varepsilon_{\text{tot}} = N_{\text{osc}}\,\varepsilon_{\text{pass}}
\simeq \frac{3^{1/4}}{4}\,\varepsilon_{\text{waist}}\sqrt{D_y}.
\end{equation}
The grid error is a systematic under-focusing with the same sign within each pass, and the coherent limit assumes that it recurs at each waist. Requiring $\varepsilon_{\text{tot}}\le\tau_K$ with $\varepsilon_{\text{waist}}=\mathcal{A}_{\text{eff}}/\nu^2$ gives \cref{eq:tracking}.

\subsection{\label{app:occupancy}Macroparticle occupancy in the pinched core}

Using the cell widths from \cref{eq:cell_widths}, the expected number of macroparticles in the central cell at the initial beam size is
\begin{equation}\label{eq:ncell}
\begin{aligned}
\bar{n}_{\text{cell}}(0)
&=
\frac{n_m\,\Delta z}{\sqrt{2\pi}\,\sigma_z}
\frac{\Delta x\,\Delta y}{2\pi\sigma_x^*\sigma_y^*}
\\[4pt]
&=
\frac{8\,c_xc_yc_z}{(2\pi)^{3/2}}
\frac{n_m}{n_xn_yn_z}.
\end{aligned}
\end{equation}
The initial beam sizes cancel exactly, so the initial peak occupancy depends only on the ratio $n_m/(n_xn_yn_z)$ and each simulator's cut multipliers.

During the collision the beam pinches vertically by the factor $R(D_y)$ of \cref{eq:compression}, so the macroparticles concentrate into a vertical extent $\sigma_y^{\text{min}}$ that spans
\begin{equation}\label{eq:ny_pinch}
n_{y,\text{pinch}} = \frac{\sigma_y^{\text{min}}}{\Delta y}
= \frac{n_y}{2\,c_y\,R(D_y)}
\end{equation}
cells in the $y$-direction, the quantity $\nu$ of \cref{eq:tracking}. Because the cell size is fixed, the number of macroparticles per cell in the core grows by the same factor $R(D_y)$, which gives the pinched-core occupancy of \cref{eq:npinch}.

\section{\label{app:method}Convergence Criterion and Uncertainty Budget}
 
This appendix gives the procedure by which a requirement $n^{\text{req}}$ and its uncertainty are extracted from a parameter sweep, summarized in \cref{sec:tuning and validation}.
 
Each \GP{} sweep point is one configuration averaged over a canonical set of 15 seeds. In the \WX{} scans, bracketing points use $5$--$15$ seeds, plateau points $3$--$5$, and the remaining points, which serve only to locate the bracket, a single seed. Two error definitions are used throughout. The seed-to-seed standard deviation $\sigma_i^{\text{seed}}$ is the run-to-run scatter, the quantity of physical interest in a study of luminosity variance, and is what the sweep figures display. The standard error on the mean, $\sigma_i = \sigma_i^{\text{seed}}/\sqrt{N_i}$ for $N_i$ contributing seeds, is the uncertainty on the estimated mean, and is the error used for every weight, covariance and $\chi^2$ of the sweep fits below.
 
Each sweep is described by a Richardson expansion in the small parameter $(n/n_0)^{-p}$,
\begin{equation}\label{eq:richardson}
\bar{\mathscr{L}}(n) = \mathscr{L}_\infty - \sum_{i=1}^{k} a_i \left(\frac{n}{n_0}\right)^{-p\,i},
\end{equation}
which is linear in $(\mathscr{L}_\infty,\,a_1,\dots,a_k)$ at fixed $(p,k)$ and is solved by weighted least squares with $W = \operatorname{diag}(1/\sigma_i^2)$. The scale $n_0$ is the geometric mean of the sampled $n$ and is a conditioning device only, affecting neither $\mathscr{L}_\infty$ nor any $\chi^2$.
 
The leading order $p$ is selected from the physically motivated error model below and checked against the convergence data. Two effects limit the accuracy of a sweep: the shot-noise contribution to the mean luminosity, modeled here as falling as $1/\mu$ with the macroparticles per cell $\mu = n_m/(n_x n_y n_z)$, and the grid error, which is second order in the cell size $h \propto 1/n$ for every symmetric kernel, as \cref{eq:kernel_expand} shows~\cite{BirdsallLangdon1985}. Contributions that remain constant along a sweep are absorbed into its conditional $\mathscr{L}_\infty$. The leading decreasing contribution then sets $p$. In the macroparticle sweeps the grid is held fixed, so its error is constant and contributes to this asymptote. With $\mu \propto n_m$, the modeled shot-noise term falls as $1/n_m$, giving $p = 1$. The alternative $p=2$ choice is included as a one-sided systematic on the fitted exponent. The $n_x$, $n_y$, and $n_z$ sweeps hold $\mu$ fixed by construction, raising $n_m$ in proportion to the cell count. The shot-noise contribution is therefore constant along each spatial sweep and absorbed into its conditional $\mathscr{L}_\infty$, leaving the second-order spatial error and $p = 2$.
 
The expansion in \cref{eq:richardson} is asymptotic, so it is admitted only where its terms decrease: at the smallest fitted $n$ we require $|T_1| > |T_2| > \dots > |T_k|$, with $T_i = a_i(n/n_0)^{-p\,i}$. Among the orders satisfying this condition, $k$ is selected per sweep by the Akaike information criterion, $\mathrm{AIC} = \chi^2 + 2(k+1)$, over candidates $k \leq N-2$. The requirement is then the last resolution at which the fitted curve sits on the tolerance boundary,
\begin{equation}\label{eq:nreq}
n^{\text{req}} = \min\bigl\{\,n^* \;:\; |\bar{\mathscr{L}}(n) - \mathscr{L}_\infty| \leq \tau\,|\mathscr{L}_\infty| \ \ \text{for all } n \geq n^*\,\bigr\},
\end{equation}
written on the absolute deviation so that it is defined whether a sweep approaches its asymptote from below or from above, and taken at the last crossing so that a non-monotone series is not reported as converged at a resolution it later leaves again.
 
\subsection{\label{app:error_budget}Uncertainty budget}
 
Because $n^{\text{req}}$ is extrapolated from a fitted curve rather than determined directly, three separate effects can move it, and the error is built from three terms accordingly. The first, $\sigma_{\text{MC}}$, asks how precisely the points pin the model: we generate $M = 2000$ variants of each fit, each picking a truncation order $k$ at random in proportion to its Akaike weight $w_k \propto \exp(-\Delta_k/2)$, where $\Delta_k$ is the amount by which order $k$ falls short of the best-scoring order, then refitting at that order and perturbing the coefficients $(\mathscr{L}_\infty, a_1, \dots, a_k)$ by a draw from a multivariate normal centered on the best-fit values with the covariance of that fit, inflated by $\max(1,\chi^2_r)$ where the fit is poor. Re-solving \cref{eq:nreq} on each variant gives the spread $\sigma_{\text{MC}} = \operatorname{std}(\ln n^{\text{req}})$. The second, $\sigma_{\text{win}}$, asks how much the answer depends on where the asymptotic window range was cut: the sweep is refit on every admissible top window down to three points, and the spread in $\ln n^{\text{req}}$ across those windows is taken. The third, $\sigma_{\text{sel}}$, asks how much it depends on which data points we selected to simulate: each data point is left out in turn and the whole procedure repeated on the remainder, giving a jackknife spread. The three are combined in quadrature,
\begin{equation}\label{eq:sigma_tot}
\sigma_{\text{tot}}^2 = \sigma_{\text{MC}}^2 + \sigma_{\text{win}}^2 + \sigma_{\text{sel}}^2 ,
\end{equation}
and it is $\sigma_{\text{tot}}$ that enters the regression weights. The last two terms dominate the $n_y^{\text{req}}$ budget at every emittance and the $n_m^{\text{req}}$ budget at every emittance but $12$ and $20$\,nm, which is the expected signature of an extrapolation from a handful of points: covariance inflation widens the distribution about an unchanged center, whereas cutting the window elsewhere or removing a point moves the center itself.
 
For \WX{}, where the converged region is simulated directly rather than fitted, a different estimator applies. The uncertainty on $n^{\text{req}}$ follows from the seed scatter at the window edges and  $\mathscr{L}_\infty$. Each scan-point mean carries a standard error $s_i/\sqrt{N_i}$ from its seeds, and we propagate these through the estimator with $4000$ Monte Carlo draws: in each draw every scan-point mean and $\mathscr{L}_\infty$ are displaced by a random amount consistent with their errors, the bracketing scan points are re-identified, and $n^{\text{req}}$ is recomputed by log--log interpolation between them. The spread of the resulting distribution of $n^{\text{req}}$ is the quoted error, assuming a Gaussian distribution of results.
 
\subsection{\label{app:robustness}Robustness of the vertical exponent}

With the per-sweep fits fixed at the orders selected above, we repeated the regression of \cref{eq:ny_fit} under three weightings and with each emittance removed in turn. Weighting by $\sigma_{\text{tot}}$ gives $q_n = 0.40 \pm 0.15$, by $\sigma_{\text{MC}}$ alone $0.31 \pm 0.04$, and equal weights $0.29 \pm 0.05$; removing single emittances moves these between $0.27$ and $0.51$, so every variant returns a positive exponent within that range. The spread between weightings, about $0.1$, is comparable to the statistical error of the adopted fit, which sets the precision to which the exponent is determined. We adopt $\sigma_{\text{tot}}$ because it is the only one of the three weightings that carries the window and point-selection instability of each $n_y^{\text{req}}$, which dominates the $n_y^{\text{req}}$ budget at every emittance.

\section{\label{app:nx_ladders}Macroparticle Scans at Fixed Horizontal Resolution}

\begin{figure*}
\centering
\includegraphics[width=\textwidth]{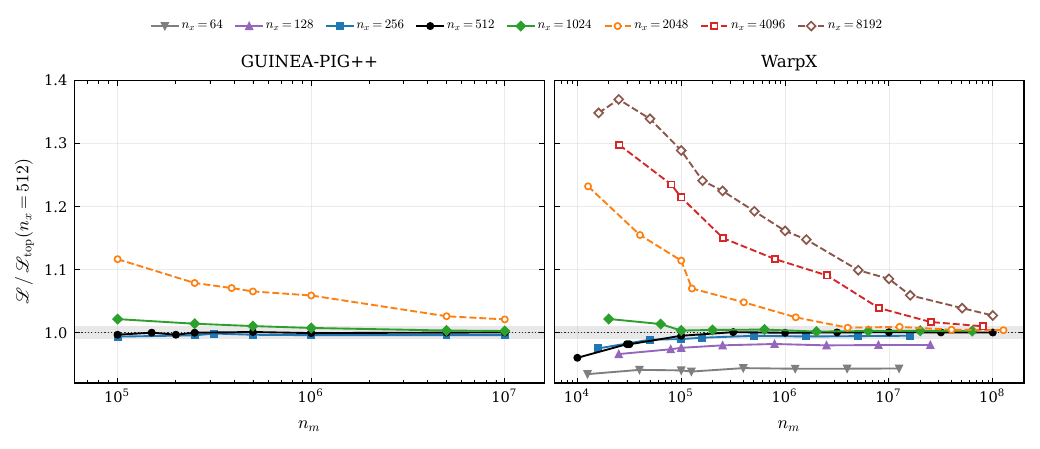}
\caption{\label{fig:nx_ladders}Luminosity versus $n_m$ at fixed $n_x$ in \GP{} (left) and \WX{} (right) at $\epsilon_y^*=20$\,nm, each normalized to the largest-$n_m$ point of its $n_x=512$ scan. Each point is a single seed run; \GP{} uses $(n_y,n_z)=(512,64)$ and \WX{} $(256,128)$. Scans that do not converge by the simulator's criterion are drawn open and dashed: in \GP{}, a change above $0.1\%$ between $n_m=5\times10^6$ and $10^7$; in \WX{}, no decade of consecutive points within $0.2\%$. The shaded band marks $\pm1\%$.}
\end{figure*}

\Cref{fig:nx_ladders} shows the $n_m$ scans at fixed $n_x$ used in \cref{sec:gp_tuning,sec:warpx_tuning} to set the horizontal resolution, at $\epsilon_y^*=20$\,nm. In \GP{}, the scans at $n_x=256$--$1024$ converge by $n_m=10^7$ and agree within $0.54\%$, while the $n_x=2048$ scan is still $2.1\%$ above them and falling at $n_m=10^7$. In \WX{}, the scans at $n_x=256$--$1024$ agree within $0.8\%$; the coarser grids remain low, by $2.0\%$ at $n_x=128$ and $5.7\%$ at $n_x=64$, at every $n_m$. The finer grids, $n_x=2048$--$8192$, start well above the converged luminosity and fall toward it as $n_m$ grows, ending $0.3\%$, $1.0\%$, and $2.7\%$ above it at the largest $n_m$ simulated. In both simulators the fine-grid scans approach the converged value from above, the behavior expected if their excess at moderate $n_m$ comes from too few macroparticles per cell rather than from horizontal resolution; only the \WX{} $n_x=2048$ scan comes within $0.5\%$ of it.

\bibliographystyle{apsrev4-2}
\bibliography{apssamp}

@phdthesis{Schulte1996,
    author = "Schulte, Daniel",
    title = "{Study of Electromagnetic and Hadronic Background in the Interaction Region of the TESLA Collider}",
    reportNumber = "DESY-TESLA-97-08, TESLA-97-08",
    school = "Hamburg U.",
    year = "1997",
    url = "https://inspirehep.net/literature/888433"
}

@misc{guineacode,
    author = "Schulte, Daniel",
    title = "{Generator of Unwanted Interactions for Numerical Experiment Analysis -- Program Interfaced to GEANT (C++ version)}",
    howpublished = "GitLab repository",
    year = "2026",
    url = "https://gitlab.cern.ch/clic-software/guinea-pig",
    note = "Accessed September 11, 2026"
}

@misc{FormentiWarpXBeamBeam2026,
  author = {Formenti, Arianna and Lehe, Remi and Huebl, Axel and Bulanov, Stepan S. and Osterhoff, Jens and Myers, Andrew and Zhang, Weiqun and Gessner, Spencer and Kicsiny, Peter and Kinderman, Anna and Nguyen, Bao and Park, Jinseo and Vay, Jean-Luc},
  title = {{A modern particle-in-cell code for beam-beam simulations of future colliders}},
  eprint = {2610.17557},
  archivePrefix = {arXiv},
  primaryClass = {physics.acc-ph},
  year = {2026},
}

@techreport{Gohil2018CLIC,
  author = {Gohil, Chetan and Schulte, Daniel and Burrows, Philip N.},
  title = {{Integrated Simulation of Dynamic Effects for the 380 GeV CLIC Design}},
  institution = {CERN},
  number = {CERN-ACC-2018-0051; CLIC-Note-1138},
  year = {2018},
  url = {https://cds.cern.ch/record/2649487},
}

@article{Nguyen2024,
  author = {Nguyen, Bao and Formenti, Arianna and Lehe, Remi and Vay, Jean-Luc and Gessner, Spencer and Fedeli, Luca},
  title = {{Comparison of WarpX and GUINEA-PIG for electron positron collisions}},
  eprint = {2405.09583},
  archivePrefix = {arXiv},
  primaryClass = {physics.acc-ph},
  doi = {10.18429/JACoW-IPAC2024-WEPC84},
  journal = {JACoW},
  volume = {IPAC2024},
  pages = {WEPC84},
  year = {2024}
}

@article{2008PhPl...15e6701V,
  author = {Vay, J.-L.},
  title = {{Simulation of beams or plasmas crossing at relativistic velocity}},
  journal = {Phys. Plasmas},
  year = {2008},
  volume = {15},
  number = {5},
  pages = {056701},
  doi = {10.1063/1.2837054}
}

@article{2024PhRvS..27f1001N,
  author = {Ntounis, Dimitrios and Nanni, Emilio Alessandro and Vernieri, Caterina},
  title = {{Luminosity and beam-induced background studies for the Cool Copper Collider}},
  eprint = {2403.07093},
  archivePrefix = {arXiv},
  primaryClass = {physics.acc-ph},
  doi = {10.1103/PhysRevAccelBeams.27.061001},
  journal = {Phys. Rev. Accel. Beams},
  volume = {27},
  number = {6},
  pages = {061001},
  year = {2024}
}

@article{2026JInst..2102024N,
  author = {Ntounis, Dimitrios and Gordon, Laith and Gray, Lindsey and Mettner, Elias and Barklow, Tim and Nanni, Emilio A. and Vernieri, Caterina},
  title = {{Beam-beam backgrounds for the Cool Copper Collider}},
  eprint = {2511.01075},
  archivePrefix = {arXiv},
  primaryClass = {hep-ex},
  reportNumber = {FERMILAB-PUB-25-0804-CSAID},
  doi = {10.1088/1748-0221/21/02/P02024},
  journal = {JINST},
  volume = {21},
  number = {02},
  pages = {P02024},
  year = {2026}
}

@article{RichardsonGaunt1927,
  author  = {Richardson, L. F. and Gaunt, J. A.},
  title   = {The deferred approach to the limit},
  journal = {Phil. Trans. R. Soc. A},
  volume  = {226},
  pages   = {299--361},
  year    = {1927},
  doi     = {10.1098/rsta.1927.0008}
}

@unpublished{c3esppu2025,
  author = {Andorf, Matthew B. and others},
  title = {{ESPPU INPUT: C$^3$ within the ``Linear Collider Vision''}},
  eprint = {2503.20829},
  archivePrefix = {arXiv},
  primaryClass = {physics.acc-ph},
  reportNumber = {FERMILAB-PUB-25-0290-CSAID},
  year = {2025},
  note = {European Strategy for Particle Physics Update input}
}

@article{Vernieri_2023,
  author = {Vernieri, Caterina and others},
  title = {{A ``Cool'' route to the Higgs boson and beyond: The Cool Copper Collider}},
  eprint = {2203.07646},
  archivePrefix = {arXiv},
  primaryClass = {hep-ex},
  reportNumber = {SLAC-PUB-17661, FERMILAB-CONF-22-311-AD-PPD-SCD-SQMS-TD},
  doi = {10.1088/1748-0221/18/07/P07053},
  journal = {JINST},
  volume = {18},
  number = {07},
  pages = {P07053},
  year = {2023}
}

@PREAMBLE{
 "\providecommand{\noopsort}[1]{}" 
 # "\providecommand{\singleletter}[1]{#1}%" 
}

@book{BirdsallLangdon1985,
  author    = {Birdsall, Charles K. and Langdon, A. Bruce},
  title     = {Plasma Physics via Computer Simulation},
  publisher = {McGraw-Hill},
  year      = {1985},
  address   = {New York},
  isbn      = {9780070053717}
}

@article{ChenYokoya1988,
  author = {Chen, Pisin and Yokoya, Kaoru},
  title = {{Disruption effects from the interaction of round $e^+e^-$ beams}},
  reportNumber = {SLAC-PUB-4339, SLAC-PUB-4339-REV},
  journal = {Phys. Rev. D},
  volume = {38},
  issue = {3},
  pages = {987--1000},
  year = {1988},
  month = {Aug},
  publisher = {American Physical Society},
  doi = {10.1103/PhysRevD.38.987},
  url = {https://link.aps.org/doi/10.1103/PhysRevD.38.987}
}

@article{Kicsiny2024,
  author = {Kicsiny, Peter and Buffat, Xavier and Nguyen, Khoi Le Nguyen and Pieloni, Tatiana and Seidel, Mike},
  title = {{Impact of beam asymmetries at the Future Circular Collider $e^+e^-$}},
  eprint = {2410.02302},
  archivePrefix = {arXiv},
  primaryClass = {physics.acc-ph},
  doi = {10.1103/PhysRevAccelBeams.27.121001},
  journal = {Phys. Rev. Accel. Beams},
  volume = {27},
  number = {12},
  pages = {121001},
  year = {2024}
}

@inproceedings{KicsinyIPAC2025,
  author = {Kicsiny, Peter and Buffat, Xavier and Iadarola, Giovanni and Akhtar, Aymen},
  title = {{Comparison of Particle-in-Cell and Soft-Gaussian Beam-Beam Solvers}},
  booktitle = {Proceedings of the 16th International Particle Accelerator Conference (IPAC'25)},
  pages = {414--417},
  year = {2025},
  doi = {10.18429/JACoW-IPAC2025-MOPM043}
}

@article{fccFSR,
  author = {Benedikt, M. and others},
  collaboration = {FCC},
  title = {{Future Circular Collider Feasibility Study Report: Volume 2, Accelerators, Technical Infrastructure and Safety}},
  eprint = {2505.00274},
  archivePrefix = {arXiv},
  primaryClass = {physics.acc-ph},
  reportNumber = {CERN-FCC-ACC-2025-0004},
  doi = {10.1140/epjs/s11734-025-01967-4},
  journal = {Eur. Phys. J. ST},
  volume = {234},
  number = {19},
  pages = {5713--6197},
  year = {2025}
}

@article{Abada2019,
  author = {Abada, A. and others},
  collaboration = {FCC},
  title = {{FCC-ee: The Lepton Collider: Future Circular Collider Conceptual Design Report Volume 2}},
  reportNumber = {CERN-ACC-2018-0057},
  journal = {Eur. Phys. J. ST},
  volume = {228},
  number = {2},
  pages = {261--623},
  year = {2019},
  doi = {10.1140/epjst/e2019-900045-4}
}

@misc{gp-calibration-code,
  author = {Gordon, Laith},
  title = {{gp-luminosity-calibration: GUINEA-PIG++ grid-resolution and macroparticle calibration for high-disruption beam-beam simulation}},
  year = {2026},
  howpublished = {[Software], GitHub},
  note = {Commit 543bef8},
  url = {https://github.com/laithgordon/gp-luminosity-calibration/commit/543bef8e1ea4e9d9c6f693b5ca2d08000ebfe07d}
}

@misc{wx-calibration-code,
  author = {Gordon, Laith},
  title = {{wx-luminosity-calibration: WarpX grid-resolution and macroparticle calibration for high-disruption beam-beam simulation}},
  year = {2026},
  howpublished = {[Software], GitHub},
  note = {Commit dad139e},
  url = {https://github.com/laithgordon/wx-luminosity-calibration/commit/dad139effbbd0a2d2016b003df9c81f401d4e858}
}

@misc{andorf2026dampingringoptimizationnatural,
      title={Damping Ring Optimization in Natural Emittance and IBS Dominated Regimes}, 
      author={Matthew Andorf and Nigel Lockyer and Emilio Nanni and Caterina Vernieri and Jared Maxson},
      year={2026},
      eprint={2609.12861},
      archivePrefix={arXiv},
      primaryClass={physics.acc-ph},
      url={https://arxiv.org/abs/2609.12861}, 
}

@InProceedings{YokoyaChen_1992,
author="Yokoya, Kaoru
and Chen, Pisin",
editor="Dienes, M.
and Month, M.
and Turner, S.",
title="Beam-beam phenomena in linear colliders",
booktitle="Frontiers of Particle Beams: Intensity Limitations",
year="1992",
publisher="Springer Berlin Heidelberg",
address="Berlin, Heidelberg",
pages="415--445",
doi="10.1007/3-540-55250-2_37",
isbn="978-3-540-46797-7"
}

@INPROCEEDINGS{Chen_IPAC_1993,
  author={Pisin Chen},
  booktitle={Proceedings of International Conference on Particle Accelerators}, 
  title={Disruption effects from the collision of quasi-flat beams}, 
  year={1993},
  volume={},
  number={},
  pages={617-619 vol.1},
  doi={10.1109/PAC.1993.308793}}

@article{PhysRevSTAB.9.044204,
  title = {Three-dimensional quasistatic model for high brightness beam dynamics simulation},
  author = {Qiang, Ji and Lidia, Steve and Ryne, Robert D. and Limborg-Deprey, Cecile},
  journal = {Phys. Rev. ST Accel. Beams},
  volume = {9},
  issue = {4},
  pages = {044204},
  numpages = {10},
  year = {2006},
  month = {Apr},
  publisher = {American Physical Society},
  doi = {10.1103/PhysRevSTAB.9.044204},
  url = {https://link.aps.org/doi/10.1103/PhysRevSTAB.9.044204}
}
 
\end{document}